\documentclass[pdflatex,sn-mathphys-num]{sn-jnl}

\usepackage{graphicx}%
\usepackage{multirow}%
\usepackage{amsmath,amssymb,amsfonts}%
\usepackage{amsthm}%
\usepackage{mathrsfs}%
\usepackage[title]{appendix}%
\usepackage{xcolor}%
\usepackage{textcomp}%
\usepackage{manyfoot}%
\usepackage{booktabs}%
\usepackage{algorithm}%
\usepackage{algorithmicx}%
\usepackage{algpseudocode}%
\usepackage{listings}%
\usepackage{siunitx}%
\usepackage{soul}%
\usepackage{hyperref}%
\usepackage{graphicx}%
\usepackage{tabularx}%
\usepackage{makecell}%

\theoremstyle{thmstyleone}%
\theoremstyle{thmstyletwo}%

\theoremstyle{thmstylethree}%

\begin{document}

\title{BC100-MultiSet: A Dataset and Multi-Task Framework for H\&E-based Breast Cancer Biomarker Prediction with Nuclear Maps for Morphological Interpretation}

\author*[1,2]{\fnm{Svetlana} \sur{Illarionova}}\email{s.illarionova@applied-ai.ru}

\author[1,2]{\fnm{Anastasiia} \sur{Studenikina}}\email{st.aa73@gmail.com}

\author[1,2]{\fnm{Sergey} \sur{Mokhnenko}}\email{s.mohnenko@gmail.com}

\author[3]{\fnm{Aida} \sur{Akaeva}}\email{aida.akaeva89@gmail.com}

\author[1,2]{\fnm{Nadezhda} \sur{Alsahanova}}\email{n.alsahanova@applied-ai.ru}

\author[4] {\fnm{Vyacheslav} \sur{Grinevich}}\email{grinevich.vn@mail.ru}

\author*[2,5,6]{\fnm{Rifat} \sur{Hamoudi}}\email{rhamoudi@sharjah.ac.ae}
\equalcont{These authors contributed equally to this work.}

\author[1,2,7]{\fnm{Maxim} \sur{Sharaev}}\email{m.sharaev@applied-ai.ru}
\equalcont{These authors contributed equally to this work.}

\affil[1]{\orgname{Applied AI Institute}, \city{Moscow}, \country{Russia}}

\affil[2]{\orgdiv{Biomedically Informed Artificial Intelligence Laboratory}, \orgname{University of Sharjah}, \city{Sharjah}, \country{United Arab Emirates}}

\affil[3]{\orgname{Loginov Moscow Clinical Scientific Center}, \city{Moscow}, \country{Russia}}

\affil[4]{\orgname{A.F. Tsyb Medical Radiological Research Center - branch of the National Medical Research Center of Radiology}, \city{Obninsk}, \country{Russia}}

\affil[5]{\orgdiv{Research Institute of Medical and Health Sciences, Department of Clinical Sciences, College of Medicine}, \orgname{University of Sharjah}, \city{Sharjah}, \country{United Arab Emirates}}

\affil[6]{\orgdiv{Division of Surgery and Interventional Science}, \orgname{University College London}, \city{London}, \country{UK}}

\affil[7]{\orgdiv{Translational Oncology Research Center, QBRI, HBKU}, \city{Doha}, \country{Qatar}}

\abstract{\textbf{Background:} Estrogen receptor (ER), progesterone receptor (PR), human epidermal growth factor receptor 2 (HER2), and Ki-67 are routinely assessed in breast cancer diagnosis. Artificial intelligence (AI) models can predict their status from hematoxylin and eosin (H\&E) sections, but typically return only patient-level scores without showing the cellular morphology of the analyzed tissue. Few public datasets pair detailed nuclear annotations with matched patient-level clinical labels, limiting models that provide cellular context.

\textbf{Methods:} We assembled BC100-MultiSet, a single-center dataset of 100 patients that links 199,839 consensus-annotated nuclei in 1,000 H\&E regions to six patient-level targets: ER, PR, HER2, Ki-67, nodal status, and luminal versus non-luminal subtype. We developed HoVer-NeXt-BCmtl, a multi-task extension of HoVer-NeXt that uses a shared encoder for patient-level classification, nuclear segmentation, and nuclear typing, with a flat or a structured classification head. Using four-fold patient-level cross-validation, we benchmarked it against 23 classification-only configurations, four segmentation pipelines, and three alternative multi-task models (CellViT++ MTL and BioGuide-equipped NuLite-H and nnU-Net).

\textbf{Results:} Multi-task models generated patient-level predictions alongside maps of individual nuclei and their cell types. Across all targets, the mean area under the curve (AUC) was 78.0 for the flat HoVer-NeXt-BCmtl, 78.9 for nnU-Net + BioGuide, 75.7 for NuLite-H + BioGuide, 65.8 for CellViT++ MTL and 81.3 for the leading classification-only configuration. Adding classification lowered binary panoptic quality (bPQ) in HoVer-NeXt-BCmtl (53.9\% flat, 52.5\% structured, vs.\ 56.1\% segmentation-only) and in CellViT++ MTL (51.7\% vs.\ 60.8\%), but not with BioGuide (NuLite-H 60.7\% vs.\ 59.8\%; nnU-Net 51.8\% vs.\ 50.2\%). Activation maps of the flat HoVer-NeXt-BCmtl head concentrated on cells, whereas BioGuide maps were diffuse and not preferentially aligned with cells.

\textbf{Conclusions:} On BC100-MultiSet, which pairs receptor labels with cell-level annotations, HoVer-NeXt-BCmtl predicted ER, PR, HER2, and subtype with AUC within the range of leading classification-only models while generating H\&E-based nuclear instance maps of cellular morphology. The maps give pathologists the cellular context of the analyzed tissue.}




\maketitle

\textbf{Highlights}

\begin{itemize}
\item Introduced BC100-MultiSet, a breast cancer dataset linking 199,839
consensus-annotated nuclei from 100 patients to six patient-level
clinical targets.

\item Developed HoVer-NeXt-BCmtl to generate patient-level predictions
and nuclear instance maps for cellular context in a single model.
The flat variant achieved a mean AUC of 84.1 across ER, PR, HER2,
and subtype, within the range of the five leading classification-only
configurations (83.7--85.5).

\item Benchmarked 23 classification-only configurations, four
dedicated nuclear segmentation pipelines (CellViT++, segmentation-only
HoVer-NeXt, NuLite-H, and nnU-Net), and four alternative multi-task models.

\end{itemize}

\textbf{Graphical Abstract}

\begin{figure}[!htbp]
  \centering
  \includegraphics[width=1.\linewidth]{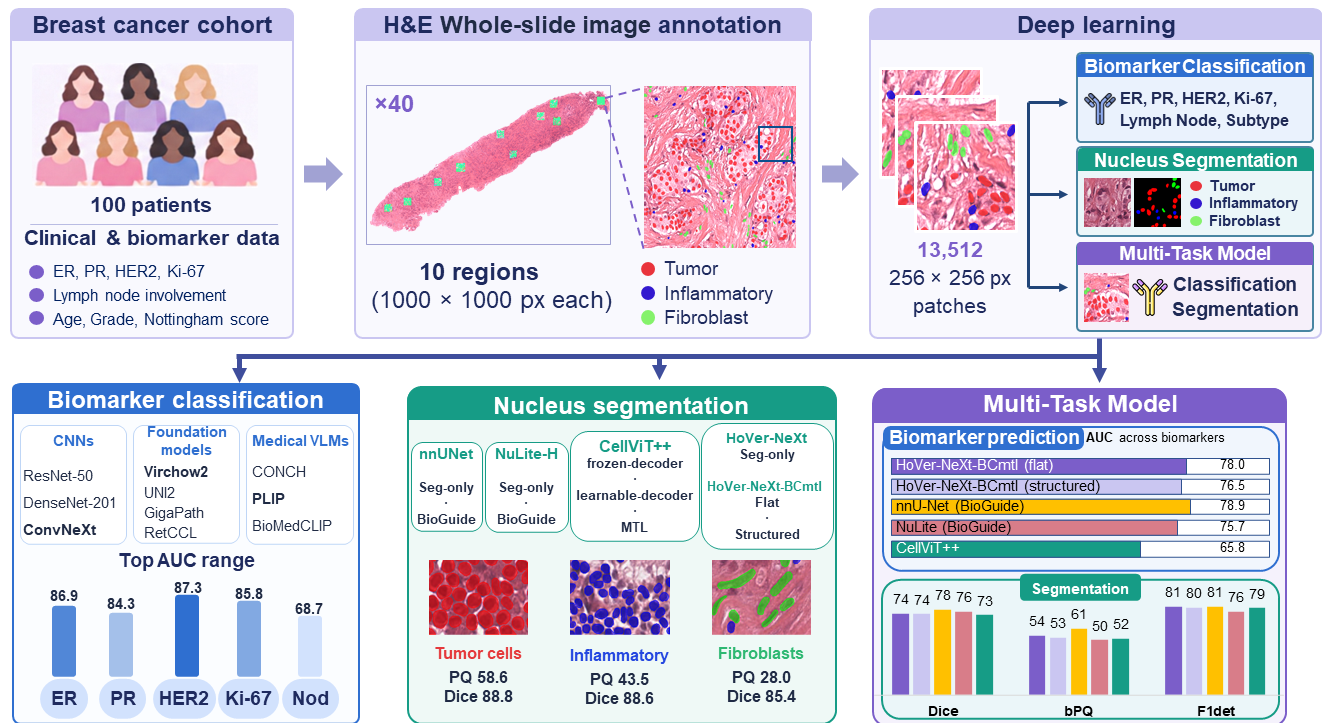}
\end{figure}

\section{Background}

Treatment selection in breast cancer depends on tumor morphology and biomarker status. Estrogen receptor (ER), progesterone receptor (PR), and human epidermal growth factor receptor 2 (HER2) status help define clinically relevant subgroups and guide systemic therapy selection~\cite{harbeck2019breast,wolff2023human}. The expansion of treatment options for HER2-low breast cancer has further highlighted the importance of accurate HER2 assessment~\cite{modi2022trastuzumab}. These biomarkers are routinely assessed by immunohistochemistry (IHC), and differ in cellular localization. ER, PR and Ki-67 are scored on nuclear immunostaining, whereas HER2 is a transmembrane receptor assessed by the intensity and completeness of circumferential membrane staining, with in situ hybridization for equivocal cases~\cite{wolff2023human}. Differences in staining protocols and variation among observers can complicate interpretation~\cite{viale2012current,baez2023interobserver}. None of these signals is visible on hematoxylin and eosin (H\&E) sections. Therefore, the prediction based on H\&E relies on indirect morphological and tissue-level correlates of receptor status, not detection of the stained protein. For HER2, such correlates include higher-grade morphology and more frequent marked nuclear pleomorphism~\cite{che2023immunohistochemical}. Routine H\&E sections also reveal the cellular organization of the tumor microenvironment, including immune and stromal components of interest in breast cancer research~\cite{salgado2015evaluation,rijthoven2026analysis,loi2014tumor,illarionova2026review}.

Deep learning has been investigated as a means of predicting breast cancer biomarker status from routine H\&E images. Early studies using convolutional neural networks (CNNs) explored the feasibility of predicting hormone receptor status~\cite{naik2020deep,rawat2020deep}. More recent approaches have used histopathology-specific pretrained encoders and foundation models, including RetCCL, Virchow2, UNI, and Prov-GigaPath~\cite{wang2023retccl,zimmermann2024virchow2,chen2024towards,xu2024whole}. Vision--language models such as PLIP, CONCH, and BioMedCLIP provide another source of pretrained image representations~\cite{huang2023visual,lu2024visual,zhang2023biomedclip}.These approaches have focused on improving the accuracy of patient-level predictions. However, they return a patient-level score but do not provide any information about the cellular composition of the regions. Therefore, pathologists cannot readily relate the prediction to the cellular composition of analyzed tissue. A model that produces nuclear instance maps along with the prediction could provide this context, but training it requires nuclear annotations paired with patient-level labels, which are rarely available.

Nuclear instance segmentation provides a complementary view by delineating individual nuclei and, when combined with cell typing, mapping the cellular composition of the tissue. HoVer-Net uses horizontal and vertical distance maps to separate neighboring nuclei, and HoVer-NeXt extends this approach with a ConvNeXt-V2 encoder and an optimized processing pipeline~\cite{graham2019hover,baumann2024hover}. Other approaches include transformer-based models such as CellViT++ and compact alternatives such as NuLite~\cite{horst2024cellvit,horst2026cellvit,tommasino2026nulite}. Variation in nuclear morphology and staining, together with densely packed or overlapping nuclei, makes instance segmentation challenging.

Evaluating biomarker prediction and nuclear segmentation together requires both types of annotation for the same patients. TCGA-BRCA provides H\&E whole-slide images and patient-level molecular and clinical data~\cite{zhao2024aligning}. Breast cancer resources such as BCSS and TIGER primarily provide tissue-region annotations~\cite{amgad2019structured,rijthoven2026analysis}, while MoNuSeg, PanNuke, and MoNuSAC provide nuclear annotations across multiple organs~\cite{kumar2019multi,gamper2019pannuke,verma2021monusac2020}. NuCLS and PanopTILs provide nucleus-level annotations for breast cancer~\cite{amgad2022nucls,liu2024panoptic}. Resources that pair detailed nuclear annotations with multiple patient-level biomarker and clinical labels remain limited, making it difficult to compare joint and dedicated models on both tasks within the same cohort.

Multi-task learning (MTL) provides a framework for sharing representations across tasks~\cite{zhang2021survey}. The general MTL literature has shown that joint training can improve or degrade performance depending on which tasks are learned together~\cite{vandenhende2021multi,standley2020tasks}. This raises a question for H\&E-based breast cancer analysis: how does training a single model to generate patient-level predictions and nuclear instance maps affect performance on each task compared with models trained separately?

In this study, we hypothesized that a shared-encoder model could generate patient-level predictions alongside nuclear instance maps while approaching the performance of dedicated models on both tasks. We also examined how incorporating prespecified relationships among selected clinical targets into the classification head affected classification and segmentation performance. To investigate these questions, we assembled BC100-MultiSet by extending our previously published BC-MultiSet dataset~\cite{illarionova2026bc}, doubling the number of patients and expanding the set of patient-level targets. We also developed HoVer-NeXt-BCmtl by adding a patient-level classification branch to HoVer-NeXt, which already performs nuclear instance segmentation and typing.

The main contributions of this work are the following:

\begin{itemize}
    \item We assembled BC100-MultiSet, a breast cancer dataset that links 199,839 consensus-annotated nuclei from 100 patients to six patient-level targets: ER, PR, HER2, Ki-67, nodal status, and luminal versus non-luminal subtype. The nuclear annotations cover tumor cells, fibroblasts, and inflammatory cells.

    \item We developed HoVer-NeXt-BCmtl, a single model that generates patient-level predictions together with nuclear instance maps, which delineate individual nuclei and assign them to tumor, fibroblast or inflammatory classes in the same H\&E regions. The maps show the cellular composition and nuclear morphology of the analyzed tissue alongside each prediction. This morphological context may help pathologists interpret the model's outputs and make informed decisions about how to use them.

    \item We evaluated two patient-level classification heads: a flat head with separate outputs for the six targets and a structured head incorporating prespecified relationships among selected targets. Using four-fold cross-validation with patient-level splits, we compared both variants with 23 classification-only configurations and four dedicated nuclear segmentation pipelines to quantify the performance trade-offs of joint modeling.
    
    \item We compared HoVer-NeXt-BCmtl with CellViT++ MTL and with BioGuide-equipped NuLite-H and nnU-Net. We found that BioGuide preserved segmentation accuracy, whereas joint training lowered it in HoVer-NeXt-BCmtl and CellViT++ MTL, and that the activation maps of HoVer-NeXt-BCmtl were the most closely aligned with nuclei. 
    
\end{itemize}

\section{Methods}

\subsection{Cohort clinicopathological characteristics}

This study utilized H\&E-stained WSIs acquired from 100 patients diagnosed with breast cancer. The tissue sections were digitized at equivalent magnification of 40$\times$ using a whole-slide scanner equipped with an Olympus UPLXAPO 20$\times$ objective (NA 0.80, working distance 0.6 mm). Standard 1 $\times$ 3-inch (25 $\times$ 75 mm) microscope slides were used. The study was approved by the Institutional Review Board and all patients provided their written informed consent to use their data in research.

The clinical reports were based on standardized IHC and FISH assays performed according to the guidelines of the American Society of Clinical Oncology/College of American Pathologists (ASCO/CAP). ER and PR status were assessed following the ASCO/CAP guideline for hormone receptor testing in breast cancer and and scored with the Allred system. The Allred score is the sum of a proportion score (0--5: 0, no positive nuclei; 1, $<$1\%; 2, 1--10\%; 3, 10--33\%; 4, 33--66\%; 5, $>$66\% of tumor nuclei positive) and an intensity score (0--3: none, weak, intermediate, strong staining), giving a total of 0 or 2--8. Tumors with a total score of $\geq$2 were classified as positive, and tumors with 0 were classified as negative. HER2 status was assigned according to the ASCO/CAP HER2 testing guidelines, based on the intensity and completeness of membranous IHC staining, using the standard 0--3+ IHC scale: 0/1+ was considered negative, 3+ positive, and 2+ equivocal, requiring FISH confirmation~\cite{allison2020estrogen, wolff2023human}. Ki-67 was evaluated according to the recommendations of the International Ki-67 in Breast Cancer Working Group. Regional lymph node involvement (Nod) was derived from the clinical stage N (N0; N1: 1--3 nodes; N2: 4--9 nodes). The classification thresholds followed established clinical criteria, including the recommendations of the St. Gallen International Consensus Conference on the Primary Therapy of Early Breast Cancer~\cite{curigliano2023understanding}.

ER, PR, and HER2 positivity was observed in 69\%, 64\%, and 36\% of patients, respectively. HER2-positive cases comprised IHC 3+ tumors and IHC 2+ tumors with FISH-confirmed amplification. According to St. Gallen criteria, 68 tumors were classified as luminal (12 luminal A, 41 luminal B/HER2-negative, 15 luminal B/HER2-positive) and 32 as non-luminal (11 triple-negative, 21 HER2-enriched). The TNM stage was available for 79 patients; 65 (82.3\%) had stage I--II and 14 (17.7\%) stage III--IV disease. Nod was positive in 50\% of patients. Histological grades were predominantly Grade 2 (57\%) and Grade 3 (35\%), with Grade 1 accounting for 8\%. Ki-67 was dichotomized at 30\%. This value is supported by the observation that automated Ki-67 values above 30\% identified a high-proliferation group with higher pathological complete response rates~\cite{klauschen2015standardized}, and recommended by the International Ki-67 Working Group~\cite{nielsen2021assessment, rewcastle2024ki67}. The detailed distribution of patients is presented in Table \ref{tab1}.

\begin{table}[htbp]
\centering
\caption{Summary of clinicopathological characteristics of the patient cohort (n = 100).}
\label{tab1}
\begin{tabular}{llr}
\toprule
\textbf{Characteristic} & \textbf{Category} & \textbf{n=patient} \\
\midrule
Age & Median (IQR), years & 52.5 (44.0--62.3) \\
ER status & Positive / Negative & 69 / 31 \\
PR status & Positive / Negative & 64 / 36  \\
HER2 status & Positive / Negative & 36  / 64 \\
Nod status & Positive / Negative & 50  / 50 \\
\addlinespace
\multicolumn{3}{l}{\textit{Molecular subtype}} \\
\quad Luminal, total & & 68 \\
\qquad Luminal A & & 12 \\
\qquad Luminal B, HER2-negative & & 41  \\
\qquad Luminal B, HER2-positive & & 15  \\
\quad Non-luminal, total & & 32  \\
\qquad Triple-negative & & 11  \\
\qquad HER2-enriched & & 21  \\
\addlinespace
Histological grade & I / II / III & 8  / 57 / 35  \\
TNM stage (n = 79 assessable) & I--II / III--IV & 65  / 14  \\
Ki-67 index & High ($\geq$ 30\%) / Low ($<$ 30\%) & 60 / 40  \\
Lymphovascular invasion (n = 89 assessable) & Present / Absent & 8 / 81 \\
\bottomrule
\end{tabular}
\end{table}

\subsection{Region-of-interest selection and cellular annotation protocol}

A senior consultant pathologist selected 10 ROIs (1000 $\times$ 1000 px) per WSI -- 1,000 ROIs in total across the cohort -- extracted blind to IHC receptor status, to ensure adequate representation of tumor tissue, stroma, and immune infiltrate. Sampling several limited fields of view per slide, reflects how pathologists assess tumors in routine practice. The ROI size was a pragmatic choice that balances tissue context (tumor architecture and the tumor--stroma interface together with individual cellular morphology) against the feasibility of exhaustive polygon-level annotation of every nucleus by two pathologists (median 5 hours per WSI). Two board-certified pathologists independently annotated all ROIs using the QuPath annotation tool. Each pathologist delineated cell boundaries as polygon outlines (GeoJSON format) and assigned each nucleus to one of three biologically motivated categories: tumor cells; fibroblasts, which include cancer-associated fibroblasts and other stromal cells; and inflammatory cells, encompassing lymphocytes, plasma cells, macrophages, neutrophils, and eosinophils. Semi-manual annotation with the StarDist QuPath extension model-Full Cell Detection script with manual naming of each cell subtype was used.

Before consensus adjudication, there was inter-rater agreement between the two annotators. This agreement was measured using Cohen's $\kappa$, which was 0.81 for tumor cells, 0.75 for inflammatory cells, and 0.57 for fibroblasts, at an intersection-over-union (IoU) threshold $\geq 0.7$. The comparatively lower agreement observed for fibroblasts is consistent with the well-documented difficulty of distinguishing spindle-shaped stromal cells from other mesenchymal elements on H\&E morphology alone, and directly motivated the subsequent consensus review step in which discordant annotations were adjudicated jointly by both pathologists.  

\begin{figure}[!htbp]
  \centering
  \includegraphics[width=1.\linewidth]{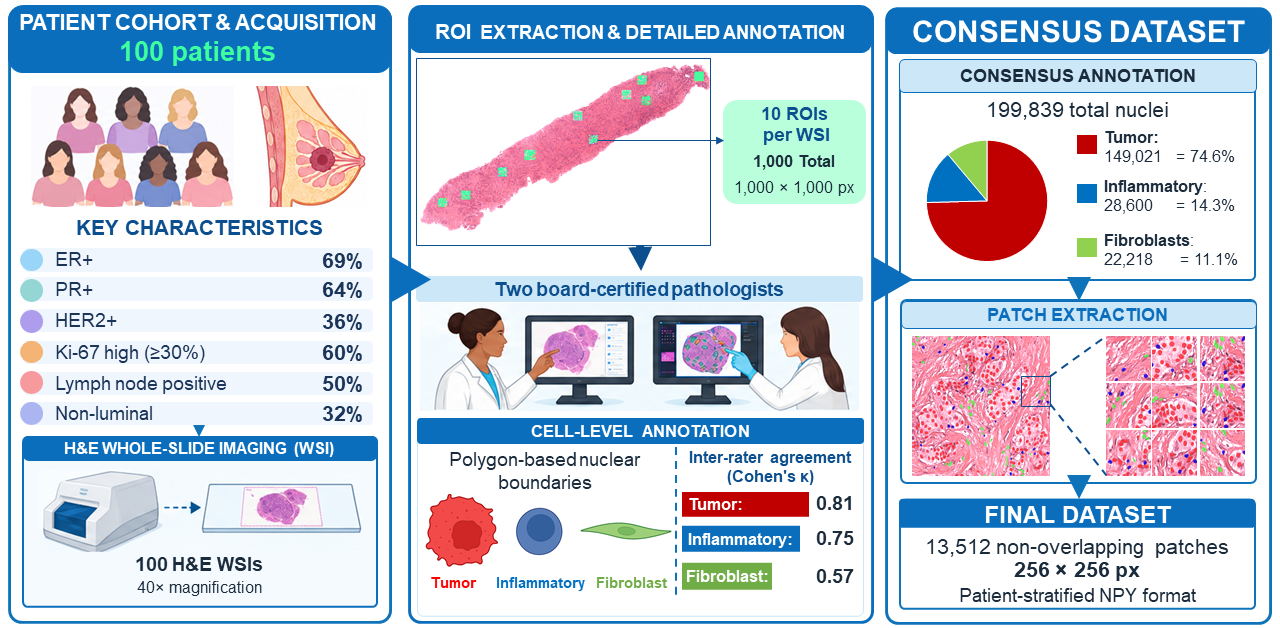}
  \caption{Workflow for breast cancer patient cohort acquisition, multi-class cell-level annotation, and patch dataset generation.} \label{fig4}
\end{figure}

The consensus annotation process yielded 199,839 annotated nuclei on the 100 WSIs. Of these, 149,021 nuclei (74.6\%) were classified as tumor cells, 28,600 (14.3\%) as inflammatory cells, and 22,218 (11.1\%) as fibroblasts. The relative proportion of each category varied between WSIs (mean composition per-slide: 74.0\% tumor, 13.2\% inflammatory, 12.8\% fibroblast), consistent with the expected heterogeneity in the composition of the TME in cases and molecular subtypes. An overview of the study materials and the workflow is provided in Figure \ref{fig4}.

Nuclear annotations were made on H\&E sections only and were independent of IHC results (ROIs were selected blind to receptor status). Patient-level targets were taken from clinical IHC reports.

\subsection{Dataset Preparation and Cross-Validation Strategy}

Each ROI was exported as a high-resolution image tile and subsequently partitioned into non-overlapping patches of 256 $\times$ 256 pixels. The resulting dataset comprised 13,512 patches, stored in NPY format within a patient-stratified directory structure. A patient-level annotation table contained a unique identifier for each patient, a pre-assigned fold for four-fold cross-validation (26, 26, 25, and 23 patients per fold), and six binarized clinical targets: ER status, PR status, HER2 status, Ki-67 proliferation index, axillary lymph node metastasis Nod, and molecular subtype (MOLT).

The allocation of patients into four non-overlapping folds for cross-validation was predetermined, thus strictly preventing the leakage of images from any patient's between the training and validation sets within a fold. A standard random split under such a complex multi-label structure would have led to distorted target distributions. Therefore, iterative stratification was applied. Consequently, the proportion of ER-positive patients maintained high stability, ranging within a narrow corridor of 65.4\% to 72.0\% across all four folds; the proportion of HER2-positive cases was strictly maintained at 34.6\%--38.5\%, and Nod-positive cases ranged from 40.0\% to 53.8\%, Table \ref{tab:fold_summary}. In addition to clinical diagnoses, for an objective assessment of digital pathology algorithms, it is important that the folds be balanced in terms of the morphological composition of the TME. The average number of annotated tumor cells, inflammatory infiltrate cells, and fibroblasts is evenly distributed across all four folds. Table \ref{tab:fold_summary} shows the equivalence of data distribution across folds, allowing for the extraction of generalizable patterns rather than adapting to the imbalances inherent in a specific sample. This approach was adopted to ensure a robust evaluation of deep learning models and to prevent metric bias caused by overfitting. The mapping between patches and patients was established by matching the patient identifier as a whole word (using regular expressions with negative lookahead/lookbehind) within the patch filenames, ensuring the prevention of erroneous partial matches.

\begin{table}[htbp]
\centering
\caption{Summary of immunohistochemical marker positivity (as a percentage) and mean annotated nuclei counts per patient.}
\label{tab:fold_summary}
\setlength{\tabcolsep}{4pt}
\begin{tabular}{lrrrrrrrr}
\toprule
\textbf{Fold} &
\textbf{ER+} & \textbf{PR+} & \textbf{HER2+} & \textbf{Ki-67+} & \textbf{Nod+} &
\shortstack{\textbf{Tumor}} &
\shortstack{\textbf{Inflammatory}} &
\shortstack{\textbf{Fibroblasts}} \\
\midrule
Fold 1 & 69.2 & 65.4 & 38.5 & 65.4 & 53.8 & 1490.5 & 326.5 & 219.8 \\
Fold 2 & 65.4 & 69.2 & 34.6 & 57.7 & 53.8 & 1491.9 & 302.5 & 225.9 \\
Fold 3 & 72.0 & 52.0 & 36.0 & 56.0 & 40.0 & 1473.9 & 280.1 & 220.2 \\
Fold 4 & 69.6 & 69.6 & 34.8 & 60.9 & 52.2 & 1505.7 & 228.2 & 222.8 \\
\bottomrule
\end{tabular}
\end{table}

\subsection{Image Preprocessing and Data Augmentation}

Stain normalization was applied to all patches using the Macenko method, preceded by luminosity standardization using the staintools library. A reference patch was selected based on maximum tissue coverage and minimum background proportion to reduce staining variability between slides while preserving nuclear morphological details.

To enhance the generalization capacity of the models, an aggressive stochastic augmentation pipeline was implemented using the Albumentations library. Transformations included random horizontal and vertical flips ($p=0.5$), 90-degree rotations ($p=0.5$), color distortion (ColorJitter: brightness $\pm20\%$, contrast $\pm20\%$, saturation $\pm15\%$, hue $\pm2\%$, $p=0.6$), Hue Saturation Value color space shifts ($p=0.4$), Gaussian blur (kernel size 3 to 7, $\sigma \in [0.1, 1.5]$, $p=0.2$), and ISO noise addition ($p=0.15$). To simulate microtomy artifacts, spatial deformations were applied using GridDistortion or ElasticTransform ($\alpha=30$, $\sigma=8$) with a probability of $p=0.25$.

\subsection{Multi-Task Learning Framework}

We propose HoVer-NeXt-BCmtl, a model that combines nuclear instance segmentation, nuclear typing, and patient-level classification from H\&E images. We add a classification branch to HoVer-NeXt~\cite{baumann2024hover} and retain its nuclear segmentation and typing output. Both tasks share a ConvNeXt-V2-Tiny encoder~\cite{woo2023convnext} with 27.9\,M parameters, pretrained on ImageNet-22k. For each patch, the classification branch applies attention pooling~\cite{ilse2018attention} to the feature map from each of the four encoder stages and concatenates the resulting vectors into a 1{,}440-dimensional descriptor. A multi-output classification head uses this descriptor to generate patch-level probabilities, which are averaged across all patches from the same patient to obtain patient-level predictions. The classification branch adds 0.39\,M parameters with the flat head or 0.97\,M with the structured head to the 36.1\,M parameters of the original HoVer-NeXt model, an increase of at most 2.7\%. The model produces nuclear maps and patch-level classification output in a single forward pass per patch.

We compare two heads on the same pooled descriptor. The flat head is the standard multi-output baseline: a shared two-layer MLP (256 and 64 units, batch normalization, dropout 0.5/0.3) followed by a single linear layer emitting all six targets as independent logits, trained with per-task binary cross-entropy of equal weight. The structured biomedical head encodes the clinical dependency graph between the targets as the wiring of the head (Table~\ref{tab_mtl_head}). ER and PR share a hormonal projection, and PR also receives the detached ER logit, reflecting that PR expression is largely downstream of a functional ER pathway. HER2 has a dedicated, task-specific projection, i.e., a projection layer whose weights are used only for HER2 and are not shared with the other targets, because it is a membrane receptor whose status is driven by ERBB2 amplification rather than by the hormonal pathway, its features are modulated by a sigmoid gate conditioned on the hormonal representation, reflecting the anti-correlation between HER2-enriched and luminal subtypes. The nodal status and Ki-67 have dedicated, task-specific projections. The binary molecular subtype is not a trained output but is computed as $-(z_{\mathrm{ER}}+z_{\mathrm{PR}})/2$ from the ER and PR logits. Head biases are initialized to the logit of the training-fold prevalence of each target, and the per-task losses are weighted by learned homoscedastic uncertainties~\cite{kendall2018multi}. Both heads use the same loss machinery -- per-task positive-class weights and masks for missing labels and for patches without nuclei so that the two differ only in structure, initialization and task weighting. The HoVer-NeXt-BCmtl variants train for 20{,}000 steps (batch 16, warm-up of 1{,}000 steps with the encoder frozen, AdamW, mixed precision) on a single V100. All classification experiments use the same four patient-level folds as the classification benchmark (26/26/25/23 patients). For segmentation we train three identical variants and differ only in the head: segmentation only (no classification branch), segmentation with the flat head, and segmentation with the structured head. 

To test whether the comparison of the two heads depended on the encoder, both heads were also attached to a U-Net trained from scratch (18.9\,M parameters) in place of the ImageNet-22k-pretrained ConvNeXt-V2-Tiny, using the same patients and folds. This pipeline predicted five targets, and its segmentation output was evaluated as pixel-level foreground Dice, which is not comparable with the panoptic metrics used for the other models. The encoder ablation showed that the head comparison on ConvNeXt-V2-Tiny was not specific to that encoder. On the U-Net trained from scratch, the structured head was nominally better than the flat head over the four imaging-driven targets (mean AUC 79.1 vs.\ 76.3), whereas on HoVer-NeXt-BCmtl it was worse (81.6 vs.\ 84.1). The structured head also reduced segmentation on the U-Net (foreground Dice 58.6 vs.\ 61.3), as it did on HoVer-NeXt-BCmtl. Biomarker performance thus did not discriminate between the encoders, and all subsequent experiments were run on HoVer-NeXt-BCmtl.

\begin{table}[htbp]
\centering
\caption{Biological hypotheses encoded in the structured multi-task learning head.}
\label{tab_mtl_head}
\begin{tabular}{p{0.45\linewidth} p{0.5\linewidth}}
\toprule
\textbf{Hypothesis} & \textbf{Architectural element} \\
\midrule
ER and PR belong to one hormonal pathway & shared projection; PR head receives the detached ER logit \\
HER2 is membrane receptor biologically distinct from the nuclear hormonal axis but statistically associated with receptor status & dedicated (task-specific)  projection with a sigmoid gate conditioned on the hormonal block \\
Molecular subtype is determined by receptor status & deterministic output $-(z_{\mathrm{ER}}+z_{\mathrm{PR}})/2$, excluded from the primary loss \\
Nodal status is the most independent target & fully dedicated (task-specific) projection \\
\bottomrule
\end{tabular}
\end{table}

A CellViT++ multi-task model (CellViT++ MTL) was adapted according to the design introduced in the 50- patient study~\cite{illarionova2026bc}: lightweight binary classification heads were attached to the spatially averaged features of the SAM-H encoder and trained jointly with the segmentation losses, $\mathcal{L}=\mathcal{L}_{\mathrm{seg}}+\lambda\sum_{k}\mathrm{CE}(y_k,\hat{y}_k)$; in the present build the heads covered all six clinical targets. As an additional multi-task baseline, we evaluate BioGuide~\cite{alsahanova2026bioguide}, a plug-and-play framework that attaches a lightweight auxiliary head to the encoder bottleneck and trains it jointly with segmentation using structured clinical descriptors as auxiliary targets. We adapt it to BC100-MultiSet by replacing the original radiological descriptors with the six patient-level biomarkers. We used BioGuide on the two segmentation backbones used in this study: the 2D nnU-Net and NuLite-H. In both cases, the segmentation-only model and its training recipe are kept unchanged; the only addition is the auxiliary BioGuide head and its loss. 

\subsection{Single-Task Biomarker Classification}

To ensure comparability across architectures, all MIL models were trained using frozen feature extractors and a unified protocol with identical patient-level four-fold cross-validation splits, hyperparameters, and random seeds. Models were trained for up to 50 epochs (batch size 32) using AdamW, learning rate $5\times10^{-4}$, weight decay $10^{-2}$, $\beta_1=0.9$, $\beta_2=0.999$, linear warm-up followed by cosine annealing, gradient clipping (maximum norm 1.0), and early stopping (patience 7). Binary cross-entropy with label smoothing ($\epsilon=0.05$) and positive class weighting was used as the primary loss, with focal loss ($\gamma=2.0$) optionally applied. Two aggregation architectures were evaluated independently: single-branch CLAM~\cite{lu2021data}, employing attention-weighted pooling and an auxiliary instance-level loss ($k=8$, weighting coefficient 0.3); and a three-layer MLP head incorporating feature projection (512 dimensions), gated attention (256-dimensional hidden layer), and softmax-weighted instance aggregation. Both heads used a dropout rate of 0.25. Classical CNNs were additionally evaluated through end-to-end fine-tuning without an MIL head, using tile-level binary classification and mean pooling of predicted probabilities for patient-level inference. In all other configurations, the original classification heads were discarded and the encoder weights remained frozen.

\subsection{Single-Task Nuclear Instance Segmentation}
\label{sec_seg_single}

Two adaptation strategies for the pretrained CellViT++ model (632 M parameters) were evaluated. In the frozen-decoder (FDec) setting, the encoder and decoder remained frozen, with only the final four task-specific output layers optimized. In the learnable-decoder (LDec) setting, the encoder was frozen and the decoder was fully trainable. NuLite-H was evaluated by plugging its ImageNet-pretrained FastViT encoder (47.9 M parameters) into the CellViT++ training pipeline: same decoder, loss functions, with the encoder fully fine-tuned. This set of configurations allows for a separate assessment of the effect of a frozen/trainable decoder (FDec/LDec), the effect of the scale and nature of the encoder pre‑training (SAM‑H vs. ConvNeXt‑V2‑Tiny vs. FastViT), and the effect of adding a classification head to the segmentation model (seg‑only vs. flat vs. structured), without conflating these three sources of difference in a single comparison.

The models were trained for up to 50 epochs (batch size 32) using AdamW (learning rate $3\times10^{-4}$, weight decay $10^{-4}$, $\beta_1=0.85$, $\beta_2=0.90$), exponential decay of the learning rate, mixed-precision training, and early stopping (patience 10) based on validation PQ. Losses comprised cross-entropy and Dice loss for nuclear segmentation; MSE and mean squared gradient error for horizontal-vertical distance maps; and a weighted combination of cross-entropy, Dice, and multiclass focal Tversky losses (0.5/0.2/0.5) for nuclear classification.

As a separate single-task segmentation baseline, we trained a 2D nnU-Net from scratch on the same tiles and patient-level folds. The network was a 2D U-Net planned by nnU-Net (seven stages, 32--512 features, 33.48 M parameters). It was trained for up to 100 epochs (batch 49) using AdamW (learning rate $10^{-3}$, weight decay $10^{-3}$), cosine decay to $2\times10^{-5}$, and nnU-Net's default Dice + cross-entropy loss with deep supervision, with nnU-Net default augmentation. 

\subsection{Non-imaging baseline}

To measure how much of each target's predictability is already available without an image, we fit a logistic regression on variables from the structured pathology report, using the same 100 patients and the same four folds as the imaging models. Features are z-scored on training-fold statistics. To avoid circularity, the admissible feature set differs by target: for ER, PR, HER2, Ki-67 and molecular subtype we use age, histological grade, lymphovascular invasion and nodal status, excluding the Nottingham score; for nodal status we use age, grade, Nottingham score and the continuous values of ER, PR, HER2 and Ki-67, excluding lymphovascular invasion and nodal status themselves because they describe the same spread process as the target. Three patients without a clinical record receive training-fold means.

\subsection{Evaluation Metrics and Statistical Analysis}

The primary metric for ranking the models was the Area Under the Curve (AUC) values attained in individual folds, reported as the mean $\pm$ standard deviation (SD). All results tables were ranked in descending order of the AUC point estimate. Pairwise differences in model performance were evaluated utilizing three statistical tests: the bootstrap test for AUC differences, DeLong’s test for comparing correlated ROC curves, and McNemar’s test for assessing paired binary predictions following binarization at the 0.5 threshold. For each pairwise comparison, $p$-values were calculated and adjusted appropriately for multiple comparisons. To facilitate an integrative interpretation of the results, a statistical consensus criterion was established. A performance difference was deemed confirmed only if statistical significance was consistent in at least two of the three tests applied (the bootstrap AUC difference test, DeLong’s test, and McNemar’s test). 

Segmentation performance was evaluated using Dice score, bPQ, mPQ, and detection F1 score ($F1_{\mathrm{det}}$). The overall Dice score was computed on the binary nucleus foreground mask, whereas class-wise Dice was computed separately for each nucleus category. bPQ measures class-agnostic instance segmentation performance, whereas mPQ summarizes class-aware PQ across the nucleus categories~\cite{foucart2023panoptic}. The detection F1 score was computed based on centroid matching between predicted and ground-truth nuclei. In addition, class-wise PQ and Dice scores for tumor, inflammatory, and fibroblast nuclei were calculated.

\subsection{Interpretability model analysis}

To assess the spatial basis of the model predictions, Grad-CAM++ was applied to the best-performing models. Architecture-specific target layers were selected to obtain meaningful spatial representations. For convolutional encoders, Grad-CAM++ was computed directly from the corresponding convolutional feature maps. For ViT-based architectures, the final-block spatial representations were reshaped into a two-dimensional feature grid before generating the activation maps. For frozen encoders, gradients were enabled only during map generation by temporarily setting \texttt{requires\_grad=True} for the relevant input tensors; encoder parameters remained frozen and were not updated. The resulting activation maps were normalized to the $[0,1]$ range and overlaid on the corresponding H\&E images to qualitatively assess the spatial regions contributing to model predictions. 

\section{Results}

\subsection{Biomarker classification}

Across all classification models, no single architecture family consistently outperformed the others \ref{tab:leaderboard}. For each target, the clusters of statistically indistinguishable top-performing models comprised both FMs and the fully fine-tuned CNNs Table \ref{tab:leading_clusters}. For ER, the leader group spanned AUC 82.6--86.9, the best was Virchow2 [C], but UNI2 [C] had the lowest inter-fold variability of any model (SD = 3.2), while CONCH and BioMedCLIP performed worse irrespective of the aggregation head. Fully fine-tuned ConvNeXt led PR (84.3) and HER2 (87.3). For Ki-67, fully fine-tuned ResNet-50 led (85.8), the ten best models fell within 81.6--85.8, and PLIP was among the leaders for Ki-67, nodal status and molecular subtype alike. Nodal status was the hardest target: fully fine-tuned DenseNet-201 led with an AUC of 68.7, and several models approached chance (minimum 51.8). The molecular subtype favored FMs, Virchow2 [M] leading (88.8), with PLIP and fine-tuned CNNs in the leader group. Because the leader clusters were statistically indistinguishable, nominal rankings should not be interpreted as evidence of architectural superiority.

\begin{table}[htbp]
\centering
\caption{Leading model clusters across biomarker classification tasks. Note. C, CLAM; M, MLP; FT, fine-tuning; FM, foundation model; VLM, vision-language model. A cluster comprises models whose difference from the task leader does not reach significance under the adopted consensus criterion ($\geq$ 2 of 3 tests: bootstrap AUC-difference test, DeLong test, McNemar's test). An asterisk (*) marks models for which exactly one of the three tests was significant (borderline cases, included in the cluster under the stated rule). The reported AUC range corresponds to the point estimates of the cluster's extreme members.}
\label{tab:leading_clusters}
\begin{tabular}{|p{0.14\textwidth}|p{0.22\textwidth}|p{0.32\textwidth}|p{0.07\textwidth}|p{0.13\textwidth}|}
\hline
\textbf{Biomarker} & \textbf{FMs} & \textbf{CNN models} & \textbf{VLMs} & \textbf{AUC range \newline (max--min)} \\
\hline
ER status & 
Virchow2 [C,M]; \newline UNI2 [C]; \newline GigaPath [C*] & ResNet-50 [FT]; \newline DenseNet-201 [FT]; \newline ConvNeXt [FT] & --- & 86.9--82.6 \\
\hline
PR status & 
GigaPath [C,M]; \newline Virchow2 [C,M]; \newline UNI2 [C,M] & ConvNeXt [FT,C,M]; \newline DenseNet-201 [FT,C]; \newline ResNet-50 [FT,C,M] & --- & 84.3--70.2 \\
\hline
HER2 status & 
UNI2 [C,M]; \newline GigaPath [C,M]; \newline Virchow2 [C,M] & ConvNeXt [FT,C,M]; \newline DenseNet-201 [FT,C]; \newline RetCCL [C]; \newline ResNet-50 [FT,C,M*] & --- & 87.3--75.9 \\
\hline
Ki-67 & 
UNI2 [C,M]; \newline GigaPath [C,M]; \newline Virchow2 [C,M] & ResNet-50 [FT,C,M]; \newline ConvNeXt [FT,C,M*]; \newline DenseNet-201 [FT,C,M]; \newline RetCCL [M] & PLIP [C] & 85.8--74.8 \\
\hline
Lymph node \newline status & 
UNI2 [C*]; \newline GigaPath [C,M]; \newline Virchow2 [C,M] & DenseNet-201 [FT,M]; \newline ConvNeXt [FT,C,M]; \newline ResNet-50 [FT,M] & PLIP [C*] & 68.7--54.8 \\
\hline
Molecular \newline subtype & 
UNI2 [C*]; \newline GigaPath [C,M]; \newline Virchow2 [C,M] & ResNet-50 [FT]; \newline ConvNeXt [FT]; \newline DenseNet-201 [FT,C] & PLIP [C] & 88.8--77.7 \\
\hline
\end{tabular}
\end{table}

The models were evaluated for all six clinical targets using patient-level four-fold cross-validation. The primary metric assessed was the mean of the four fold-wise patient-level AUCs (fold-mean AUC). The cross-target fold-mean AUC matrix for all models is presented in Table \ref{tab:leaderboard}. 

\begin{table*}
\centering
\caption{Performance of all model configurations across six breast cancer biomarker classification tasks. Values are AUC (\%) as mean $\pm$ SD across cross-validation folds; the Mean AUC column is the arithmetic mean of the six task-level point estimates. Models are ordered by descending Mean AUC. [FT] = end-to-end fine-tuning; [C] = clustering-constrained attention multiple-instance learning aggregation of frozen features; [M] = trainable MLP head on frozen features}
\label{tab:leaderboard}
\resizebox{\textwidth}{!}{%
\footnotesize
\begin{tabular}{llccccccc}
\hline
\textbf{Model} & \textbf{Model type} & \textbf{ER} & \textbf{PR} & \textbf{HER2} & \textbf{Ki-67} & \textbf{Nod} & \textbf{MOLT} & \textbf{Mean AUC} \\
\hline
ConvNeXt [FT] & CNN & 82.6$\pm$11.4 & \textbf{84.3$\pm$6.4} & \textbf{87.3$\pm$10.8} & 85.4$\pm$3.7 & 64.9$\pm$11.3 & 83.5$\pm$15.4 & \textbf{81.3} \\
Virchow2 [C] & FM & \textbf{86.9$\pm$8.0} & 84.2$\pm$6.1 & 82.9$\pm$8.7 & 83.1$\pm$3.0 & 62.4$\pm$19.7 & 87.1$\pm$6.6 & \textbf{81.1} \\
DenseNet-201 [FT] & CNN & 83.0$\pm$16.0 & 81.2$\pm$3.3 & 86.6$\pm$6.8 & 83.4$\pm$5.6 & \textbf{68.7$\pm$9.9} & 83.5$\pm$10.0 & \textbf{81.1} \\
Virchow2 [M] & FM & \textbf{86.9$\pm$11.0} & 83.4$\pm$6.0 & 82.9$\pm$9.6 & 83.7$\pm$5.9 & 57.3$\pm$13.6 & \textbf{88.8$\pm$7.9} & \textbf{80.5} \\
ResNet-50 [FT] & CNN  & 84.1$\pm$15.1 & 80.6$\pm$7.2 & 82.8$\pm$14.3 & \textbf{85.8$\pm$6.0} & 64.8$\pm$7.0 & 82.7$\pm$14.5 & \textbf{80.1} \\
UNI2 [C] & FM & 85.1$\pm$3.2 & 82.0$\pm$4.5 & 86.7$\pm$7.8 & 84.3$\pm$7.4 & 54.8$\pm$4.0 & 86.5$\pm$2.2 & \textbf{79.9} \\
GigaPath [C] & FM & 84.4$\pm$8.6 & 84.2$\pm$3.9 & 80.7$\pm$11.3 & 82.8$\pm$4.7 & 61.3$\pm$16.2 & 85.6$\pm$7.0 & \textbf{79.8} \\
GigaPath [M] & FM & 81.8$\pm$11.5 & 81.2$\pm$2.1 & 77.3$\pm$17.6 & 80.8$\pm$4.5 & 63.4$\pm$14.4 & 85.9$\pm$7.8 & \textbf{78.4} \\
ConvNeXt [C] & CNN & 75.2$\pm$8.9 & 79.5$\pm$6.4 & 80.4$\pm$12.8 & 81.6$\pm$6.5 & 63.9$\pm$3.7 & 78.2$\pm$6.6 & \textbf{76.5} \\
ResNet-50 [C] & CNN & 77.0$\pm$7.5 & 78.3$\pm$11.3 & 85.3$\pm$3.1 & 84.1$\pm$5.1 & 52.2$\pm$11.7 & 75.6$\pm$11.8 & \textbf{75.4} \\
PLIP [C] & VLM & 76.4$\pm$11.3 & 71.0$\pm$6.5 & 78.4$\pm$8.5 & 77.9$\pm$8.2 & 62.5$\pm$4.0 & 84.7$\pm$6.7 & \textbf{75.2} \\
DenseNet-201 [C] & CNN & 77.0$\pm$9.4 & 73.3$\pm$7.5 & 84.7$\pm$8.5 & 81.2$\pm$4.3 & 56.7$\pm$8.1 & 77.7$\pm$5.7 & \textbf{75.1} \\
UNI2 [M]  & FM & 73.3$\pm$7.7 & 80.0$\pm$2.7 & 84.6$\pm$7.5 & 79.4$\pm$2.5 & 53.9$\pm$9.8 & 79.4$\pm$9.4 & \textbf{75.1} \\
ConvNeXt [M] & CNN & 74.8$\pm$6.4 & 75.4$\pm$7.4 & 79.2$\pm$11.3 & 74.9$\pm$2.2 & 56.3$\pm$3.5 & 77.1$\pm$8.9 & \textbf{72.9} \\
ResNet-50 [M] & CNN & 70.7$\pm$15.1 & 70.2$\pm$6.0 & 78.1$\pm$5.8 & 81.6$\pm$4.0 & 56.4$\pm$9.1 & 72.2$\pm$13.4 & \textbf{71.5} \\
DenseNet-201 [M] & CNN & 70.6$\pm$10.3 & 64.4$\pm$7.8 & 79.3$\pm$3.8 & 76.0$\pm$1.7 & 62.1$\pm$12.8 & 73.4$\pm$15.2 & \textbf{71.0} \\
PLIP [M] & VLM & 70.4$\pm$7.9 & 69.7$\pm$4.9 & 72.7$\pm$9.8 & 68.7$\pm$3.0 & 58.2$\pm$6.3 & 77.5$\pm$11.9 & \textbf{69.5} \\
RetCCL [C] & FM & 72.4$\pm$13.6 & 68.1$\pm$10.0 & 75.9$\pm$5.7 & 73.3$\pm$7.9 & 60.0$\pm$9.9 & 64.6$\pm$10.3 & \textbf{69.0} \\
RetCCL [M] & FM & 63.8$\pm$10.8 & 66.8$\pm$5.5 & 73.8$\pm$5.7 & 74.8$\pm$7.5 & 62.7$\pm$5.3 & 66.4$\pm$6.5 & \textbf{68.0} \\
CONCH [C] & VLM & 58.2$\pm$12.7 & 59.7$\pm$15.3 & 70.4$\pm$8.5 & 66.6$\pm$2.0 & 51.8$\pm$8.7 & 58.9$\pm$4.8 & \textbf{60.9} \\
CONCH [M] & VLM & 53.3$\pm$9.4 & 63.7$\pm$5.1 & 66.1$\pm$5.2 & 66.9$\pm$13.1 & 53.1$\pm$8.9 & 58.7$\pm$11.4 & \textbf{60.3} \\
BioMedCLIP [C] & VLM & 56.9$\pm$11.7 & 63.6$\pm$4.7 & 64.9$\pm$5.9 & 62.7$\pm$10.7 & 55.5$\pm$11.1 & 55.1$\pm$13.2 & \textbf{59.8} \\
BioMedCLIP [M] & VLM & 56.8$\pm$14.6 & 54.9$\pm$9.6 & 62.9$\pm$9.4 & 60.5$\pm$9.2 & 58.2$\pm$10.6 & 59.7$\pm$6.7 & \textbf{58.8} \\
\hline
MTL approach\\
\hline
HoVer-NeXt-BCmtl [flat] & MTL & 85.7$\pm$4.7 & 81.6$\pm$11.5 & 83.7$\pm$12.6 & 78.9$\pm$4.0 & 52.7$\pm$12.6 & 85.5$\pm$4.8 & \textbf{78.0} \\
HoVer-NeXt-BCmtl [struct] & MTL & 81.5$\pm$7.4 & 81.2$\pm$10.6 & 81.0$\pm$14.7 & 75.3$\pm$7.6 & 57.6$\pm$11.3 & 82.5$\pm$7.6 & \textbf{76.5} \\
NuLite-H [BioGuide]& MTL & 85.7 $\pm$ 10.1 & 74.9 $\pm$ 12.5 & 79.9 $\pm$ 12.3 & 73.4 $\pm$ 6.6 & 55.3 $\pm$ 6.9 & 85.1 $\pm$ 10.4 & \textbf{75.7} \\
nnU-Net [BioGuide] & MTL & 84.0 $\pm$ 4.8 & 81.4 $\pm$ 5.4 & 85.6 $\pm$ 7.6 & 79.9 $\pm$ 8.5 & 58.5 $\pm$ 6.1 & 84.1 $\pm$ 5.1 & \textbf{78.9} \\
CellViT++ & MTL & 67.3$\pm$7.8 & 67.6$\pm$12.3 & 77.1$\pm$8.1 & 65.3$\pm$6.1 & 48.7$\pm$14.1 & 68.8$\pm$8.3 & \textbf{65.8} \\
\bottomrule
\end{tabular}%
}
\end{table*}

\begin{figure}[!htbp]
  \centering
  \includegraphics[width=1.\linewidth]{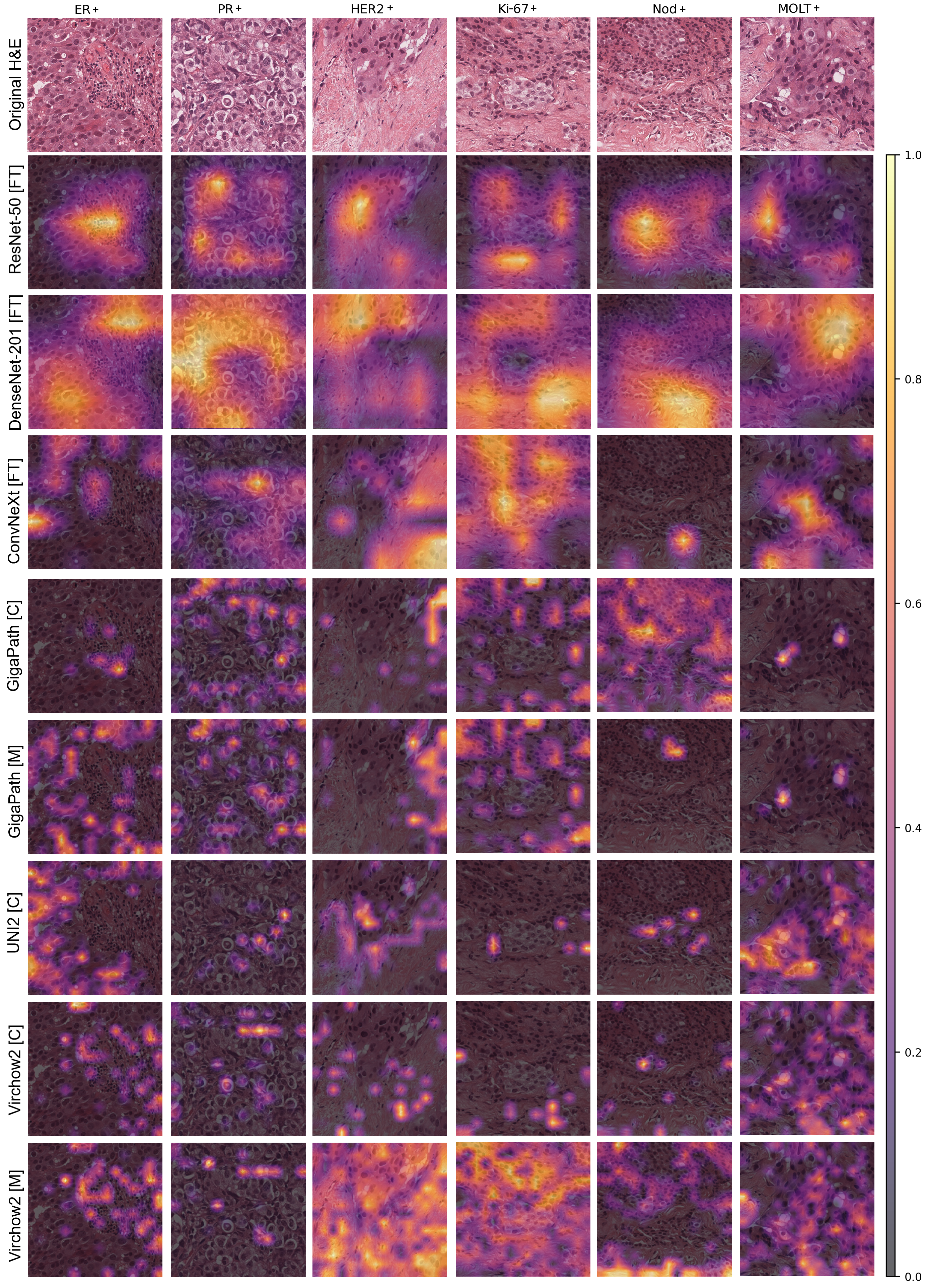}
  \caption{Grad-CAM++ visualizations for eight classifiers on representative H\&E fragments positive for ER, PR, HER2, Ki-67, Nod, and MOLT. 
  Top rows: original fragment and reference nuclear segmentation (red - tumor cells; blue — inflammatory cells; green — fibroblasts). Each map is normalized min-max to the range [0, 1] (color scale). Fragments are selected to cover different cell densities.} \label{fig2}
\end{figure}

\subsubsection{Classification Explainability Analyses}

To characterize the spatial basis of the model predictions, Grad-CAM++ maps were compared with reference nuclear annotations in representative regions with varying cellular density (Figure \ref{fig2}). ResNet-50 and DenseNet-201 frequently exhibited broad, non-cellular activation patterns; for example, ResNet-50 showed peak HER2 activation in stromal regions lacking tumor cells, while its Ki-67 and MOLT predictions were activated around rather than within the main tumor regions. ConvNeXt generated less broad activation patterns, but HER2 and Nod signals were predominantly stromal. FMs generally exhibited more localized, cellular-scale activation. GigaPath+CLAM and GigaPath+MLP showed a similar ER location but differed in spatial specificity, with CLAM additionally highlighting inflammatory regions. Virchow2+CLAM and Virchow2+MLP produced broadly similar localized patterns for ER, PR, and MOLT, although both showed substantially stronger inflammatory-region activation for ER than UNI2 or GigaPath. Their activation patterns diverged more markedly for HER2 and Ki-67, with Virchow2+MLP generating extensive high-intensity regions that covered substantial portions of the analyzed images.

\subsection{Non-imaging baseline}
The pathology report alone predicts the six AUCs targets between 66.4 and 82.6 Table~\ref{tab_clinical_baseline}. For ER, PR, HER2, and molecular subtype, imaging significantly adds to the AUC values over the report, indicating that H\&E morphology carries information beyond the report variables. This does not mean that the models detect the biomarker proteins. The image models therefore predict receptor status from indirect morphological and tissue-level correlates. For nodal status, the report (74.8) exceeds every imaging model (best 68.7): no architecture or the benchmark we tested extracts more nodal information from the primary tumor than a clinician already has. 

\begin{table}[htbp]
\centering
\caption{Patient-level AUC of a logistic regression on the structured pathology report (no image), fold-mean $\pm$ SD over the same four folds as the imaging benchmark, against the best of the imaging models.}
\label{tab_clinical_baseline}
\begin{tabular}{lccc}
\toprule
\textbf{Target} & \textbf{Report only} & \textbf{Best imaging} & $\Delta$ \\
\midrule
ER & 73.9 $\pm$ 7.9 & \textbf{86.9$\pm$8.0} & $+$13.0 \\
PR & 66.4 $\pm$ 9.6 & \textbf{84.3$\pm$6.4} & $+$17.9 \\
HER2 & 66.9 $\pm$ 7.3 & \textbf{87.3$\pm$10.8} & $+$20.4 \\
Molecular subtype & 74.9 $\pm$ 7.0 & \textbf{88.8$\pm$7.9} & $+$13.9 \\
Ki-67 & 82.6 $\pm$ 4.5 & \textbf{85.8$\pm$6.0} & $+$3.2 \\
Nodal status & \textbf{74.8 $\pm$ 4.6} & 68.7$\pm$9.9 & $-$6.1 \\
\bottomrule
\end{tabular}
\end{table}

\subsection{Nuclear instance segmentation}

Although CellViT++ (LDec) achieved the highest overall segmentation metrics, the performance of all evaluated models was broadly comparable, whereas nnU-Net was lowest (Table \ref{tab:segm1}). In particular, CellViT++ (FDec) and HoVer-NeXt (seg-only) were indistinguishable, with differences remaining within the fold-level variability. Thus, the substantially larger frozen encoder did not confer a measurable segmentation advantage. NuLite-H and CellViT++ share the decoder, losses, training procedure, evaluation metrics and test-time augmentation and differ only in the encoder and its transfer strategy, their bPQ differed by 1.0 point, which is consistent with encoder scale not being the main determinant of segmentation quality.

\begin{table}[htbp]
\centering
\caption{Nuclei segmentation on BC100-MultiSet, mean $\pm$ SD across 4 folds, aggregation per patient.}
\label{tab:segm1}
\begin{tabular}{lcccc}
\toprule
Model & Dice & bPQ & mPQ & F1\textsubscript{det} \\
\midrule
HoVer-NeXt (seg-only)
& 75.3 $\pm$ 2.0
& 56.1 $\pm$ 2.1
& 39.2 $\pm$ 1.3
& 82.1 $\pm$ 0.8 \\
HoVer-NeXt-BCmtl + flat
& 74.2 $\pm$ 2.3
& 53.9 $\pm$ 2.6
& 36.5 $\pm$ 1.9
& 80.5 $\pm$ 1.5 \\
HoVer-NeXt-BCmtl + structured
& 73.8 $\pm$ 2.2
& 52.5 $\pm$ 2.4
& 34.9 $\pm$ 1.3
& 80.0 $\pm$ 1.1 \\
\hline
NuLite-H
& 76.9 $\pm$ 1.9
& 59.8 $\pm$ 2.4
& 42.0 $\pm$ 1.9
& 83.6 $\pm$ 1.0 \\
NuLite-H + BioGuide  
& \textbf{77.8 $\pm$ 1.8} 
& 60.7 $\pm$ 2.1 
& 42.0 $\pm$ 1.7 
& 80.6 $\pm$ 0.9 \\
nnU-Net (seg-only) 
& 74.8 $\pm$ 1.1 
& 50.2 $\pm$ 1.2 
& 32.7 $\pm$ 1.8 
& 75.9 $\pm$ 0.8 \\
nnU-Net + BioGuide 
& 76.4 $\pm$ 1.7 
& 51.8 $\pm$ 1.5 
& 34.4 $\pm$ 1.1 
& 76.2 $\pm$ 0.7 \\
\hline
CellViT++ (FDec)
& 75.4 $\pm$ 2.1
& 57.6 $\pm$ 2.3
& 39.2 $\pm$ 1.6
& 82.5 $\pm$ 1.3 \\
CellViT++ (LDec)
& 77.3 $\pm$ 1.9
& \textbf{60.8 $\pm$ 1.9}
& \textbf{43.4 $\pm$ 1.2}
& \textbf{83.9 $\pm$ 1.0} \\
CellViT++ MTL
& 73.1 $\pm$ 2.0
& 51.7 $\pm$ 2.4
& 30.1 $\pm$ 2.7
& 79.4 $\pm$ 1.5 \\
\bottomrule
\end{tabular}
\end{table}

Class-aware detection showed larger differences (Table~\ref{tab:segm2}). Detection F1 by HoVer-NeXt (seg-only) detected inflammatory and fibroblast nuclei better than CellViT++ (FDec). Comparable class-agnostic segmentation therefore did not imply equivalent nuclear-type classification. Class-specific PQ and Dice (Table~\ref{tab:segm3}) confirmed that no model was uniformly superior. CellViT++ (LDec) is the leader in  PQ for all cell types, while NuLite H + BioGuide is the leader in Dice. The main benefit of CellViT++ (LDec) was concentrated in inflammatory nuclei (PQ 43.5), a minority class in the training data, which may indicate greater sensitivity to minority-class morphology after decoder adaptation.

\begin{table}[htbp]
\centering
\caption{Detection F1 by nuclear types segmentation on BC100-MultiSet, mean $\pm$ SD across 4 folds, aggregation per patient.}
\label{tab:segm2}
\begin{tabular}{lcccc}
\toprule
Method & Tumor & Inflammatory & Fibroblast & All \\
\midrule
HoVer-NeXt (seg-only)
& \textbf{80.7 $\pm$ 1.0}
& \textbf{65.2 $\pm$ 1.9} 
& \textbf{44.0 $\pm$ 1.0} 
& 82.1 $\pm$ 0.8 \\
HoVer-NeXt-BCmtl + flat
& 77.8 $\pm$ 1.6 
& 61.8 $\pm$ 3.1 
& 41.0 $\pm$ 1.9 
& 80.5 $\pm$ 1.5 \\
HoVer-NeXt-BCmtl + structured
& 77.1 $\pm$ 1.4 
& 61.3 $\pm$ 2.8 
& 40.2 $\pm$ 1.6 
& 80.0 $\pm$ 1.1 \\
\hline
NuLite-H
& \textbf{80.7 $\pm$ 0.8}
& 53.7 $\pm$ 2.5
& 41.3 $\pm$ 3.2
& 83.6 $\pm$ 1.0 \\
NuLite-H + BioGuide  
& 77.6 $\pm$ 0.9 
& 50.3 $\pm$ 3.0 
& 38.5 $\pm$ 3.6 
& 80.6 $\pm$ 0.9 \\
nnU-Net (seg-only) 
& 74.8 $\pm$ 1.1 
& 50.2 $\pm$ 1.2 
& 32.7 $\pm$ 1.8 
& 75.9 $\pm$ 0.8 \\
nnU-Net + BioGuide 
& 75.1 $\pm$ 0.7 
& 49.3 $\pm$ 1.5 
& 32.9 $\pm$ 1.7 
& 76.2 $\pm$ 0.7 \\
\hline
CellViT++ (FDec)
& 76.4 $\pm$ 0.8
& 45.2 $\pm$ 2.8
& 37.2 $\pm$ 2.0
& 82.5 $\pm$ 1.3 \\
CellViT++ (LDec)
& \textbf{80.7 $\pm$ 0.6}
& 53.9 $\pm$ 2.2
& 42.0 $\pm$ 3.4
& \textbf{83.9 $\pm$ 1.0} \\
CellViT++ MTL
& 74.3 $\pm$ 0.9
& 40.1 $\pm$ 2.5
& 36.7 $\pm$ 2.3
& 79.4 $\pm$ 1.7 \\
\bottomrule
\end{tabular}
\end{table}

\begin{table}[htbp]
\centering
\footnotesize 
\setlength{\tabcolsep}{4pt}
\caption{Class-specific nuclei segmentation on BC100-MultiSet, mean $\pm$ SD across 4 folds, aggregation per patient.}
\label{tab:segm3}
\begin{tabular}{lcccccc}
\toprule
& \multicolumn{2}{c}{Tumor} &
\multicolumn{2}{c}{Inflammatory} &
\multicolumn{2}{c}{Fibroblast} \\
\cmidrule(lr){2-3}
\cmidrule(lr){4-5}
\cmidrule(lr){6-7}
Method & PQ & Dice & PQ & Dice & PQ & Dice \\
\midrule
HoVer-NeXt (seg-only)
& 55.3 $\pm$ 2.6
& 86.0 $\pm$ 1.1
& 35.7 $\pm$ 1.3
& 83.5 $\pm$ 0.4
& 26.6 $\pm$ 1.1
& 79.0 $\pm$ 1.2 \\
HoVer-NeXt-BCmtl + flat
& 52.7 $\pm$ 2.7 
& 84.8 $\pm$ 1.0 
& 32.9 $\pm$ 2.2 
& 83.2 $\pm$ 1.7 
& 23.9 $\pm$ 1.8 
& 78.3 $\pm$ 1.5\\
HoVer-NeXt-BCmtl + structured 
& 51.8 $\pm$ 2.7 
& 84.2 $\pm$ 1.0 
& 30.2 $\pm$ 0.9 
& 82.4 $\pm$ 1.9 
& 22.7 $\pm$ 1.3 
& 77.4 $\pm$ 1.0\\
\hline
NuLite-H
& 57.6 $\pm$ 2.5
& 86.4 $\pm$ 1.3
& 40.9 $\pm$ 1.7
& 87.2 $\pm$ 0.9
& 27.6 $\pm$ 2.8
& 81.6 $\pm$ 1.5\\
NuLite-H + BioGuide  
& 57.6 $\pm$ 1.6 
& \textbf{88.8 $\pm$ 0.9} 
& 41.2 $\pm$ 1.7 
& \textbf{88.6 $\pm$ 0.6} 
& 27.1 $\pm$ 2.1 
& \textbf{85.4 $\pm$ 0.3} \\
nnU-Net (seg-only) 
& 51.3 $\pm$ 1.3 
& 87.8 $\pm$ 0.6 
& 35.1 $\pm$ 2.7 
& 88.1 $\pm$ 0.5 
& 16.6 $\pm$ 1.1 
& 83.7 $\pm$ 0.3 \\
nnU-Net + BioGuide 
& 51.8 $\pm$ 1.3 
& 87.8 $\pm$ 0.6 
& 35.0 $\pm$ 3.0 
& 88.0 $\pm$ 0.6 
& 16.3 $\pm$ 0.8 
& 83.5 $\pm$ 0.5 \\
\hline
CellViT++ (FDec)
& 53.9 $\pm$ 2.3
& 85.4 $\pm$ 1.6
& 37.9 $\pm$ 1.8
& 85.4 $\pm$ 0.6
& 25.9 $\pm$ 1.7
& 80.8 $\pm$ 1.0\\
CellViT++ (LDec)
& \textbf{58.6 $\pm$ 2.3} 
& 86.9 $\pm$ 1.2
& \textbf{43.5 $\pm$ 0.8}
& 87.4 $\pm$ 0.2
& \textbf{28.0 $\pm$ 1.7}
& 81.2 $\pm$ 1.5\\
CellViT++ MTL
& 51.2 $\pm$ 2.8
& 83.5 $\pm$ 1.6 
& 27.8 $\pm$ 0.6 
& 82.1 $\pm$ 0.9
& 25.5 $\pm$ 2.1
& 76.9 $\pm$ 1.3\\
\bottomrule
\end{tabular}
\end{table}

The effect of joint training on segmentation depended on the architecture (Tables~\ref{tab:segm1}--\ref{tab:segm3}). In HoVer-NeXt-BCmtl, adding the classification head reduced performance relative to HoVer-NeXt (seg-only): bPQ fell from 56.1 to 53.9 (flat) and 52.5 (structured), with parallel declines in Dice (75.3 to 74.2 and 73.8), mPQ (39.2 to 36.5 and 34.9) and detection F1 (82.1 to 80.5 and 80.0). The structured head was below the flat head in all four folds, and class-wise metrics followed the same pattern. This may probably be due to the fact that classification objectives may compete with segmentation for capacity of the shared encoder, because patient-level labels are weak at the patch level and may bias the encoder towards global rather than local boundary features. CellViT++ MTL showed larger declines. In contrast, BioGuide did not reduce Dice or PQ, NuLite-H improved from 59.8 to 60.7 bPQ and nnU-Net from 50.2 to 51.8, although detection F1 for NuLite-H insignificant fell in all three nuclear classes. NuLite-H + BioGuide achieved the highest absolute performance among the multi-task models.

\subsection{Multi-task learning}

We proposed an approach that allows nuclear instance segmentation and six-target biomarker classification to be performed jointly within a single network. To evaluate this approach, we trained HoVer-NeXt-BCmtl variants that differ only in the classification head (flat vs.\ biomedically structured). Two BioGuide-based networks (NuLite-H and nnU-Net) and CellViT++ MTL served as multi-task comparators.

Table \ref{tab:leaderboard} (lower rows) reports their patient-level AUCs. On the four imaging-driven targets (ER, PR, HER2, MOLT), the flat HoVer-NeXt-BCmtl head reached a fold-mean AUC of 84.1, within the range of the five best single-task configurations, and the structured head reached 81.6, the corresponding values were 83.8\% for nnU-Net + BioGuide and 81.4\% for NuLite-H + BioGuide. For nodal status, all multi-task configurations performed below the best single-task models, consistent with the weaker morphological signature of this target. None of the differences between multi-task and single-task leaders, or between HoVer-NeXt-BCmtl and the BioGuide variants, was statistically significant under the consensus criterion.

\begin{figure}[htbp]
\centering
\includegraphics[width=\textwidth]{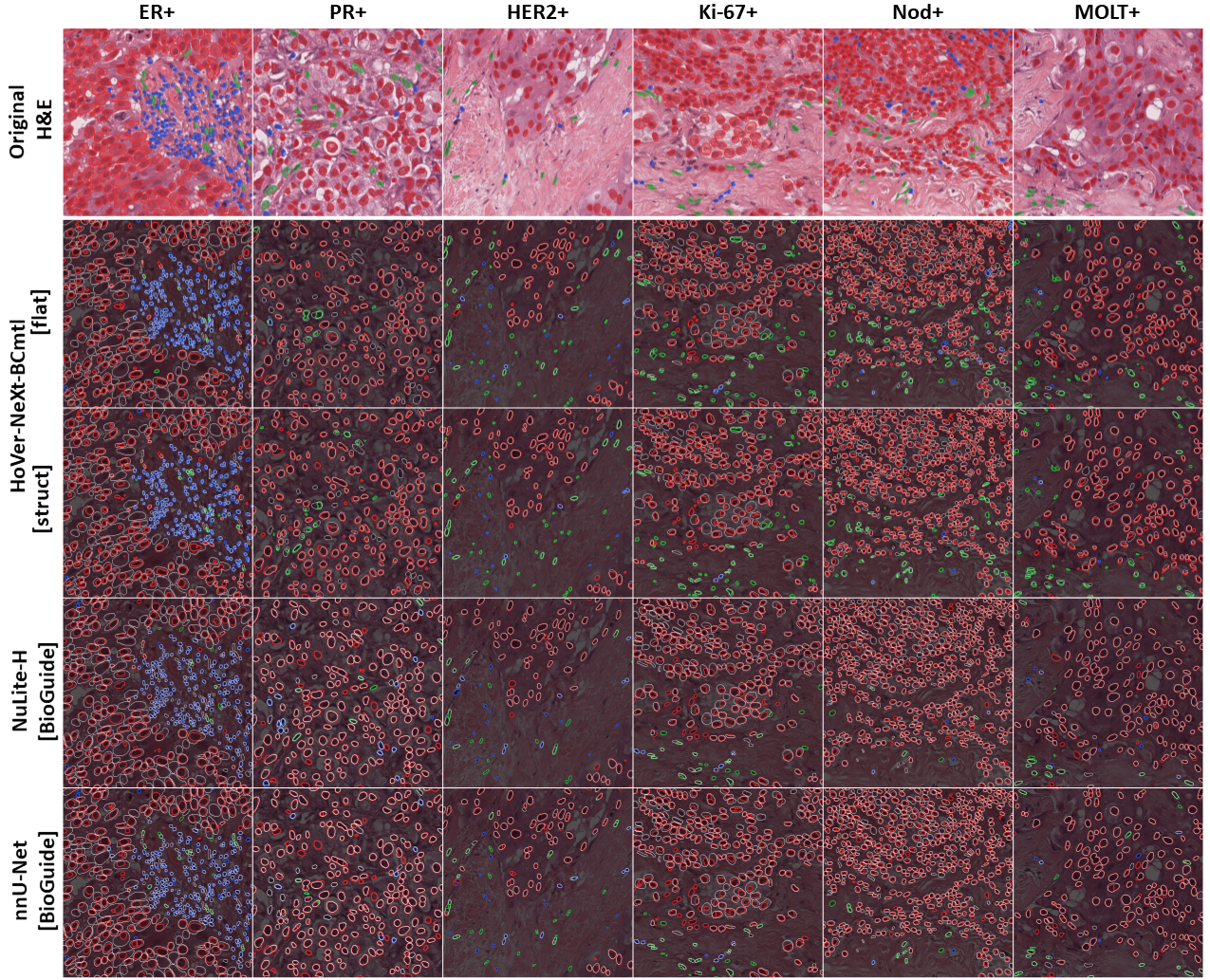}
\caption{Qualitative comparison of nuclear instance segmentation by the multi-task models on representative H\&E fragments positive for ER, PR, HER2, Ki-67, Nod, and MOLT.
Top rows: original H\&E patch with ground-truth instance masks. Subsequent rows: predictions of HoVer-NeXt-BCmtl (flat and structured heads), NuLite-H [BioGuide] and nnU-Net [BioGuide] overlaid on the H\&E patch, and boundary comparison: \textbf{white} contours -- ground truth, colored contours -- model predictions, \textcolor{red}{red}\,=\,Tumor, \textcolor{blue}{blue}\,=\,Inflammatory, \textcolor{green}{green}\,=\,Fibroblast.}
\label{fig_5}
\end{figure}

All MTL delineated nuclei across all six representative images with near-identical predictions, Figure~\ref{fig_5}. Agreement with the reference annotations was good, with mean tumor-nucleus Dice scores of 72\% varying across images. Agreement was highest in sparsely cellular HER2-positive and MOLT-positive regions and lowest in the densely cellular, infiltrated ER-positive region, where predicted nuclei were smaller and more spatially separated than the larger, contiguous reference annotations. The inflammatory infiltrate was delineated, whereas isolated lymphocytes and elongated fibroblast nuclei were less reliably segmented. NuLite-H and nnU-Net with BioGuide produced visually comparable delineations of tumor nuclei, with differences mainly in minority classes, in line with Table~\ref{tab:segm2}. Nuclear-class assignments were concordant in 93\% of pixels classified as nuclear by all models. 

\begin{figure}[!htbp]
  \centering
  \includegraphics[width=1.\linewidth]{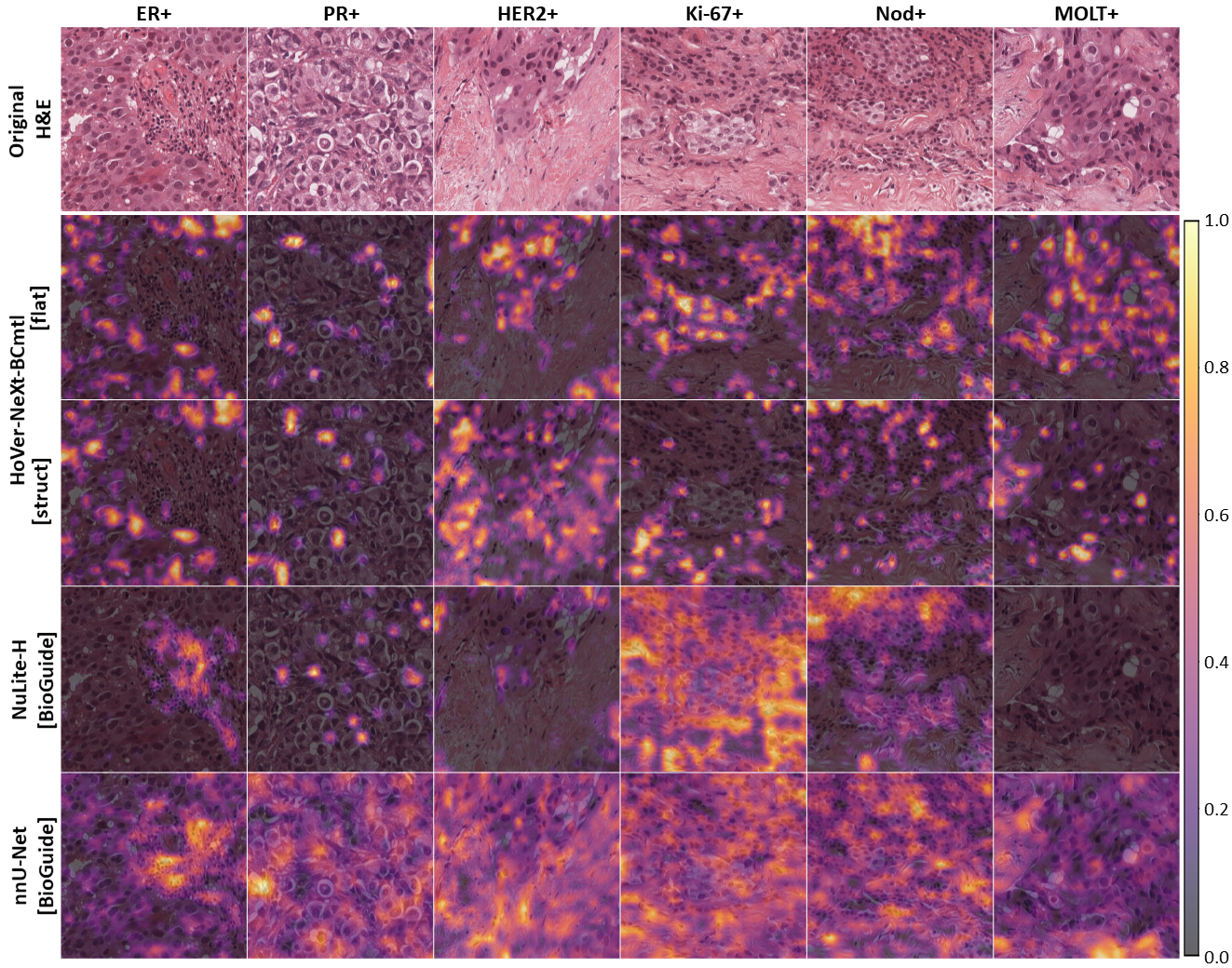}
  \caption{Grad-CAM++ visualisations for the multi-task models on the same fragments as in Fig.~\ref{fig_5}. Top row: original H\&E fragment. Subsequent rows: HoVer-NeXt-BCmtl (flat and structured heads), NuLite-H [BioGuide] and nnU-Net [BioGuide]. Each map is normalized min-max to the range [0, 1] (color scale). Fragments are selected to cover different cell densities.} 
\label{fig_6}
\end{figure}

Grad-CAM++ maps of the four multi-task models on the same six fragments (Figure~\ref{fig_6}) differed more between models than between biomarkers. The activation maps of the HoVer-NeXt-BCmtl structured and flat heads were broadly similar for ER and PR. For ER, both variants primarily localized scattered tumor cells while largely excluding the inflammatory infiltrate. In contrast, the flat head showed activation patterns more closely aligned with tumor-cell rich regions, with little activation in stromal regions, particularly for HER2 and MOLT. Because HER2 is a membrane protein not resolved on H\&E, this alignment indicates that the model attends to tumor-cell-rich tissue rather than to the HER2 signal itself. For Ki-67, the strongest activation peaks corresponded to morphologically more malignant-appearing cells, whereas the structured head exhibited a more diffuse activation pattern that was less clearly associated with nuclear density. Notably, prominent HER2 activation peaks overlapped with necrotic regions, which may reflect a grade-related morphological proxy rather than a HER2-specific feature. The BioGuide baselines behaved differently from each other and from HoVer-NeXt-BCmtl. For ER, NuLite-H, despite the same AUC as the flat head (85.7\%), concentrated activation on the inflammatory infiltrate. For PR, it highlighted single tumor cells, as both HoVer-NeXt-BCmtl heads did. HER2 activation was confined to a few faint tumor foci. Ki-67 activation spread over most of the fragment, including non-tumor nuclei, with the brightest peaks on single stromal nuclei. Nod activation was concentrated in the tumor region at the top of the fragment with almost no stromal activation, and MOLT showed essentially no activation. nnU-Net showed extensive activation for all markers. For ER it focused on the inflammatory infiltrate with scattered tumor islands, and for HER2 and MOLT it strongly highlighted stroma and necrosis while activation over tumor cells was diffuse, without distinct peaks.

\section{Discussion}

In this study, we introduced BC100-MultiSet, a breast cancer H\&E dataset integrating pixel-wise single-nucleus annotations with patient-level clinical and molecular information. BC100-MultiSet is the expanded version of BC-MultiSet dataset from our earlier publication~\cite{illarionova2026bc}: the initial release paired 109,180 consensus-annotated nuclei from 50 patients with ER, PR, and HER2 labels, whereas the present version covers 100 patients and 199,839 nuclei and adds Ki-67, and lymph node status as clinical targets. Existing resources are largely divided between tissue-level datasets, such as BCSS~\cite{amgad2019structured}, TIGER~\cite{rijthoven2026analysis}, BEETLE~\cite{lems2025multicentric}, and BRCA-QuPath-Annot~\cite{shahraki2026malignant}, which provide regional annotations without systematic nuclear delineation, and nuclear benchmarks such as MoNuSeg, PanNuke~\cite{gamper2019pannuke}, and MoNuSAC, which span multiple organs and therefore do not directly characterize breast tissue. The breast-specific NuCLS dataset~\cite{amgad2022nucls} provides nuclear bounding boxes but is restricted to TNBC. BC100-MultiSet contains 199,839 consensus-annotated nuclei, comparable in scale to PanNuke (189,793 nuclei across 19 tissue types)~\cite{gamper2019pannuke}, but focused exclusively on breast tissue and annotated at the pixel level. A central feature of BC100-MultiSet is the linkage between cellular annotations and six patient-level binary targets such as ER, PR, HER2, Ki-67, nodal status, and molecular subtype. This design enables joint investigation of nuclear morphology and tissue composition in relation to clinically relevant biomarkers. 

For the single-task classification benchmark, the large pathology-specific FMs, including Virchow2 and UNI2, did not demonstrate consistent superiority over conventional CNN architectures (ResNet-50, DenseNet-201 and ConvNeXt) when evaluated on task-specific biomarker prediction. Fully fine-tuned CNNs achieved the nominal best performance in four of six tasks (PR, HER2, Ki-67, and lymph node status) and belonged to the statistically indistinguishable leader cluster in two additional tasks (ER and molecular subtype). These findings are consistent with previous evidence that full fine-tuning can outperform frozen-feature transfer when training and test data are sampled from the same distribution~\cite{kumar2022fine}. Full end-to-end fine-tuning of the FMs was not evaluated in the present cohort because of the limited sample size relative to the scale of these models. The study indicates that, under the evaluated transfer-learning settings, substantially smaller fully fine-tuned CNNs can achieve comparable task-specific performance, and that ConvNeXt in particular is a strong baseline for breast-cancer biomarker classification.

The central contribution of the MTL experiments lies in the potential for improved interpretability rather than superior predictive performance. The six-target mean AUC of HoVer-NeXt-BCmtl (78.0\% flat, 76.5\% structured) and of the BioGuide baselines (78.9\% and 75.7\%) was below that of the best single-task model (81.3\%), and CellViT++ MTL was markedly lower (65.8\%). The gap was largest for Ki-67 and nodal status. Because none of the differences reached significance under the consensus criterion, the gap should be regarded as nominal rather than established. Joint training also lowered segmentation accuracy in HoVer-NeXt-BCmtl (bPQ 56.1 vs.\ 53.9 for the flat head) and in CellViT++ MTL, but not in the BioGuide baselines.

The main value of the proposed MTL framework lies in the additional cellular context it provides for each prediction compared with the aforementioned classification models. This may offer a more directly verifiable representation than post hoc saliency maps, which frequently highlighted non-cellular regions in our single-task models and have recognized reliability limitations~\cite{ghassemi2021false}. Such maps can be compared with expert annotations and used to derive explicit cellular features, consistent with the concept-based interpretability paradigm~\cite{koh2020concept, rudin2019stop, diao2021human}. In our approach, the segmentation task is designed to make the data representation more visually transparent. Since the classifier uses the same feature maps as those employed for nuclear segmentation, each patient-level prediction is accompanied by a map of individual nuclei and their classes that a pathologist can check against the image. This advantage is particularly evident in images showing clusters of tumor tissue surrounded by stroma. Both BioGuide baselines reached comparable AUCs (nnU-Net + BioGuide had the highest mean among the multi-task models) but produced activation that was diffuse, extended into stroma and necrosis, or nearly absent, and was no more aligned with nuclei than expected by chance. The flat HoVer-NeXt-BCmtl head instead concentrated activation on nuclear-dense tumor regions, especially in tumor-rich fragments surrounded by stroma. In contrast, the CNNs exhibited an exceptionally broad activation region extending into acellular areas, Figure~\ref{fig2}. In the FMs, although the activation foci were spatially localized and more closely resembled individual cells, it is quite difficult to identify specific histoarchitectural patterns directly associated with the structural organization of the tumor tissue, Figure~\ref{fig2}. Thus, the moderate reduction in discriminative performance relative to the best-performing conventional classifiers (mean AUC of 78.0 vs. 81.3) should be considered alongside the qualitative improvement in the alignment of activation maps with cellular regions, an aspect that cannot be adequately captured by the AUC metric. This gain in interpretability came at the cost of a modest reduction in segmentation performance (bPQ of 56.1 versus 53.9 for the flat head). Equal AUC also does not imply equal evidence. For ER, NuLite-H and the flat head had identical AUCs (85.7\%), yet NuLite-H relied on the inflammatory infiltrate and the flat head on tumor cells, so discrimination metrics alone cannot reveal which tissue a model uses. Importantly, the introduction of biologically grounded constraints did not improve predictive performance. The structured head, which explicitly encodes dependencies involving hormonal pathways, HER2 modulation, and deterministic prediction of molecular subtypes, yielded inferior results compared with its flat counterpart. These findings indicate that biologically plausible relationships do not necessarily translate into effective architectural design choices.

\begin{table}[htbp]
\centering
\footnotesize 
\setlength{\tabcolsep}{4pt} 
\caption{Change in AUC for ER, PR, and HER2 status prediction when moving from 50 to 100 patients.}
\label{tab:auc_50_100}
\begin{tabular}{lccc}
\toprule
\textbf{Model} & \textbf{ER AUC (50$\to$100)} & \textbf{PR AUC (50$\to$100)} & \textbf{HER2 AUC (50$\to$100)} \\
\midrule
Virchow2
& 86.3$\to$86.9 (+0.6)
& 92.3$\to$84.2 ($-$8.1)
& 89.1$\to$82.9 ($-$6.2) \\
ConvNeXt
& 76.9$\to$82.6 (+5.7)
& 90.2$\to$84.3 ($-$5.9)
& 85.4$\to$87.3 (+1.9) \\
ResNet-50
& 67.3$\to$84.1 (+16.8)
& 80.7$\to$80.6 ($-$0.1)
& 79.5$\to$82.8 (+3.3) \\
HoVer-NeXt 
& 49.7$\to$85.7 (+36.0)
& 53.0$\to$81.6 (+28.6)
& 62.6$\to$83.7 (+21.1) \\
nnU-Net + BioGuide  
& 72.4$\to$83.2 ($+$10.8) 
& 70.7$\to$82.5 ($+$11.8) 
& 75.9$\to$82.4 ($+$6.5) \\
CellViT++ (MTL)
& 39.5$\to$67.3 (+27.8)
& 52.3$\to$67.6 (+15.3)
& 73.4$\to$77.1 (+3.7) \\
\bottomrule
\end{tabular}
\end{table}

The effect of cohort size further suggests that the relative advantage of FMs depends on the amount of task-specific training data. In the smaller 50-patient cohort, Virchow2 showed a substantially larger performance advantage over conventional CNNs for ER and HER2. With 100 patients, this gap narrowed considerably: fully fine-tuned ConvNeXt and DenseNet-201 reached comparable mean AUCs and became statistically indistinguishable from Virchow2. For ER classification, performance was generally maintained or improved; for example, ResNet-50 increased in AUC from 67.3\% to 84.1\%. In contrast, PR classification showed a decrease in AUC for some of the strongest models, most notably Virchow2, from 92.3\% in the 50-patient cohort to 84.2\% in the 100-patient cohort. Rather than indicating reduced model quality, this pattern may reflect the increased biological and pre-analytical heterogeneity introduced by the additional patients, and performance estimates obtained from the larger cohort may therefore provide a more conservative and potentially more representative assessment of generalization. The 100-patient cohort also highlighted the importance of the aggregation strategy used with foundation-model features, although the pattern was model-dependent. For UNI2, CLAM-based aggregation consistently outperformed direct MLP-based aggregation across all six targets, indicating that spatially structured multiple-instance learning can provide a more effective mechanism for integrating patch-level representations. For Virchow2, the two heads were comparable on ER and HER2, CLAM was better on PR and nodal status, and the MLP head was better on Ki-67 and molecular subtype (mean AUC 81.1 vs.\ 80.5). The manner in which histological features are aggregated therefore remains an important determinant of downstream performance, but its optimal choice appears to depend on the encoder. 

The effect of dataset size was particularly pronounced for MTL. After expansion to 100 patients, the flat configuration reached AUCs of 85.7\% for ER and 81.6\% for PR (Table \ref{tab:auc_50_100}), the largest gains of any model family. The nnU-Net + BioGuide baseline exhibited the same pattern of high data sensitivity for classification: moving from 50 to 100 patients substantially improved its AUCs for ER ($72.4 \to 83.2$), PR ($70.7 \to 82.5$), and HER2 ($75.9 \to 82.4$), matching the substantial gains observed in HoVer-NeXt. This suggests that MTL benefited from the larger amount of task-specific supervision, but, the available results do not establish a specific data-volume threshold.

In the present study, the segmentation benchmarks serve an auxiliary role: they establish that the nuclear maps on which the interpretability of the MTL predictions rests are of adequate quality, and they contextualize the choice of encoder, without aiming to advance segmentation methodology per se (Tables \ref{tab:segm_50_100}, and \ref{tab:class_pq}, whose 50-patient columns reproduce the values reported for the pilot dataset in~\cite{illarionova2026bc}). In this supporting capacity, CellViT++ (FDec), using a frozen 632-million-parameter SAM-H encoder, was indistinguishable from HoVer-NeXt (seg-only), which uses a 27.9-million-parameter fully trainable ConvNeXt-V2-Tiny encoder, across all four integral segmentation metrics; NuLite-H was likewise indistinguishable from CellViT++ (LDec). These results suggest that the amount and location of task-specific fine-tuning may be at least as important as the scale of encoder pre-training for this task. Despite its segmentation penalty, HoVer-NeXt-BCmtl remained clearly above nnU-Net (bPQ 53.9 vs.\ 50.2; mPQ 36.5 vs.\ 32.7; F1\textsubscript{det} 80.5 vs.\ 75.9) and CellViT++ MTL (51.7, 30.1, and 79.4), although it was below the best dedicated configuration (bPQ 60.8). A compact, fully trainable encoder is therefore sufficient to generate nuclear maps of adequate quality for the MTL interpretation. Adding the BioGuide branch to nnU-Net changed segmentation metrics by an amount comparable to the fold-level SD or smaller.

The comparatively low AUC observed for lymph node status may reflect the limited information about nodal involvement contained in images of the primary tumor. Nodal status is determined by the presence of tumor cells beyond the primary lesion and may therefore be only indirectly associated with primary-tumor morphology. Consequently, image-based prediction may provide less information for this endpoint than variables already available in routine clinical assessment. Consistent with this interpretation, Dawood et al.\ showed that WSI-based biomarker predictors can exploit correlated clinical and morphological characteristics, particularly indicators of tumor aggressiveness, as proxy signals~\cite{dawood2026confounding}. For lymph node status, Xu et al.\ reported an AUC of 61.3\% using clinical variables alone~\cite{xu2021predicting}, compared with 68.7\% in the present image-based benchmark. Differences in cohorts and available feature sets preclude a direct quantitative comparison, but the findings nevertheless indicate that clinical information can provide substantial predictive signal for this endpoint.

\begin{table}[htbp]
\centering
\footnotesize 
\setlength{\tabcolsep}{4pt} 
\caption{Change in nuclei segmentation and detection metrics when moving from 50 to 100 patients.}
\label{tab:segm_50_100}
\begin{tabular}{lcccc}
\toprule
\textbf{Model} & \textbf{Dice (50$\to$100)} & \textbf{bPQ (50$\to$100)} & \textbf{mPQ (50$\to$100)} & \textbf{F1\textsubscript{det} (50$\to$100)} \\
\midrule
HoVer-NeXt (seg-only)
& 79.7$\to$75.3 ($-$4.4)
& 48.7$\to$56.1 (+7.4)
& 40.9$\to$39.2 ($-$1.7)
& 72.6$\to$82.1 (+9.5) \\
nnU-Net (seg-only) 
& 75.0$\to$76.2 ($+$1.2) 
& 50.4$\to$51.6 ($+$1.2) 
& 33.1$\to$34.4 ($+$1.3) 
& 75.3$\to$76.1 ($+$0.8) \\
nnU-Net + BioGuide 
& 75.2$\to$76.5 ($+$1.3) 
& 50.4$\to$51.5 ($+$1.1) 
& 32.9$\to$34.1 ($+$1.2) 
& 75.2$\to$76.0 ($+$0.8) \\
CellViT++ (FDec)
& 72.4$\to$75.4 (+3.0)
& 54.3$\to$57.6 (+3.3)
& 36.1$\to$39.2 (+3.1)
& 78.3$\to$82.5 (+4.2) \\
CellViT++ (LDec)
& 74.2$\to$77.3 (+3.1)
& 56.3$\to$60.8 (+4.5)
& 41.4$\to$43.4 (+2.0)
& 80.2$\to$83.9 (+3.7) \\
CellViT++ (MTL)
& 73.5$\to$73.1 ($-$0.4)
& 54.2$\to$51.7 ($-$2.5)
& 33.3$\to$30.1 ($-$3.2)
& 79.0$\to$79.4 (+0.4) \\
\bottomrule
\end{tabular}
\end{table}

\begin{table}[htbp]
\centering
\caption{Class-specific PQ at 50 and 100 patients.}
\label{tab:class_pq}
\footnotesize
\setlength{\tabcolsep}{4pt}
\begin{tabularx}{\textwidth}{@{}l>{\centering\arraybackslash}XXX@{}}
\toprule
\textbf{Model} & \makecell{\textbf{Tumor PQ}\\(50$\to$100)} & \makecell{\textbf{Inflammatory PQ}\\(50$\to$100)} & \makecell{\textbf{Fibroblast PQ}\\(50$\to$100)} \\
\midrule
HoVer-NeXt (seg-only)
& 53.2$\to$55.3 ($+$2.1)
& 43.2$\to$35.7 ($-$7.5)
& 26.3$\to$26.6 ($+$0.3) \\
nnU-Net (seg-only) 
& 49.8$\to$51.7 ($+$1.9) 
& 33.8$\to$34.7 ($+$0.9) 
& 15.8$\to$16.7 ($+$0.9) \\
nnU-Net + BioGuide
& 50.2$\to$51.6 ($+$1.4) 
& 33.0$\to$33.8 ($+$0.8) 
& 15.4$\to$16.9 ($+$1.5) \\
CellViT++ (FDec)
& 48.6$\to$53.9 ($+$5.3)
& 34.1$\to$37.9 ($+$3.8)
& 25.6$\to$25.9 ($+$0.3) \\
CellViT++ (LDec)
& 53.5$\to$58.6 ($+$5.1)
& 42.4$\to$43.5 ($+$1.1)
& 28.2$\to$28.0 ($-$0.2) \\
CellViT++ (MTL)
& 47.0$\to$51.2 ($+$4.2)
& 27.7$\to$27.8 ($+$0.1)
& 25.3$\to$25.5 ($+$0.2) \\
\bottomrule
\end{tabularx}
\end{table}

The main limitation of this study is the single-center design. The images were obtained using the same equipment in one center, and all patients were recruited from the same institution. This limits the generalizability of the findings to other cohorts of patient. It is worth noting that only 10 ROIs 1,000 x 1,000 pixels were analyzed per WSI, so intra-tumor heterogeneity and tumor boundaries may not be adequately represented. Nevertheless, this approach was chosen because it is similar to the practice of real-world pathology, where a pathologist carefully examines only a few fields of view. For the task of binary classification of biomarkers, FMs were evaluated only as frozen encoders, while CNNs were also fine‑tuned, so the comparison does not concern the fine‑tuned FMs. The hyperparameters were identical for all encoders. Several limitations concern the nuclear maps. They describe nuclear morphology and tissue composition in H\&E and do not show where a biomarker is expressed. This matters most for HER2, a membrane protein whose assessment rests on circumferential membrane staining that H\&E does not display. HER2 predictions from H\&E must therefore rely on indirect morphological correlates.

\section{Conclusions}

We assembled BC100-MultiSet, a breast cancer dataset that links
199,839 consensus-annotated nuclei from 100 patients to six
patient-level clinical targets. By pairing nuclear annotations with
clinical labels from the same patients, the dataset supports joint
training and evaluation of models at the nuclear and patient levels.
Using a common patient-level cross-validation protocol, we benchmarked
23 classification-only configurations and four dedicated nuclear
segmentation pipelines.

We proposed HoVer-NeXt-BCmtl by adding a patient-level classification
branch to HoVer-NeXt. The resulting model generates patient-level
predictions and maps of individual nuclei and their predicted cell
types from the same H\&E regions. For ER, PR, HER2, and luminal versus
non-luminal subtype, the flat variant achieved a mean AUC of 84.1,
within the range of the five leading classification-only configurations
(83.7--85.5). Across all six targets, its mean AUC was 78.0,
compared to 81.3 for the leading classification-only configuration.
The structured variant achieved a lower mean AUC of 81.6 across the
four receptor and subtype targets. Binary panoptic quality (bPQ) was
53.9\% for the flat variant and 52.5\% for the structured variant,
compared with 56.1\% for segmentation-only HoVer-NeXt and 60.8\%
for the best-performing dedicated segmentation configuration.

However, the main achievement of this work is that a single model delivers patient-level biomarker predictions together with nuclear instance maps of cellular morphology. It gives pathologists the cellular context of the analyzed tissue while reviewing the model's output. For the membrane-localized HER2, it provides tumor-cell context only. This approach offers a promising way to support morphological interpretation and help pathologists make informed decisions about how to use AI predictions.

\section*{List of abbreviations}

\begin{description}\setlength{\itemsep}{1pt}
\item[ASCO/CAP] American Society of Clinical Oncology / College of American Pathologists
\item[AUC] area under the curve
\item[BCSS] Breast Cancer Semantic Segmentation dataset
\item[bPQ] binary panoptic quality
\item[CLAM] clustering-constrained attention multiple instance learning
\item[CNN] convolutional neural network
\item[CONCH] contrastive learning from captions for histopathology
\item[ER] estrogen receptor
\item[FDec] frozen decoder
\item[FISH] fluorescence in situ hybridization
\item[FM] foundation model
\item[FT] end-to-end fine-tuning
\item[Grad-CAM] gradient-weighted class activation mapping
\item[H\&E] hematoxylin and eosin
\item[HER2] human epidermal growth factor receptor 2
\item[IHC] immunohistochemistry
\item[IoU] intersection over union
\item[IQR] interquartile range
\item[LDec] learnable decoder
\item[MIL] multiple instance learning
\item[MLP] multilayer perceptron
\item[MOLT] molecular subtype (classification target)
\item[MoNuSAC] Multi-Organ Nuclei Segmentation And Classification
\item[MoNuSeg] Multi-Organ Nuclei Segmentation
\item[mPQ] mean panoptic quality
\item[MSE] mean squared error
\item[MTL] multi-task learning
\item[Nod] regional lymph node involvement (classification target)
\item[NuCLS] nucleus classification, localization and segmentation
\item[PLIP] Pathology Language--Image Pretraining
\item[PQ] panoptic quality
\item[PR] progesterone receptor
\item[RetCCL] retrieval with clustering-guided contrastive learning
\item[ROC] receiver operating characteristic
\item[ROI] region of interest
\item[SAM] Segment Anything Model
\item[SD] standard deviation
\item[TCGA] The Cancer Genome Atlas
\item[TCGA-BRCA] TCGA breast invasive carcinoma cohort
\item[TIGER] Tumor InfiltratinG lymphocytes in breast cancER
\item[TME] tumor microenvironment
\item[TNBC] triple-negative breast cancer
\item[TNM] tumor node metastasis
\item[ViT] vision transformer
\item[VLM] vision-language model
\item[WSI] whole-slide image
\end{description}

\section*{Declarations}

\bmhead{Ethics approval and consent to participate}
The study was conducted in accordance with the Declaration of Helsinki and approved by the Institutional Review Board of the "Skolkovo Institute of Science and Technology", Moscow, Russia (No 22 of 16 June 2026). All patients provided written informed consent. Patient identifiers were replaced by de-identified numeric codes prior to dataset release.

\bmhead{Consent for publication}
Not applicable.

\bmhead{Availability of data and materials}
The dataset of 50 patients is available at https://doi.org/10.5281/zenodo.20717567. 
The dataset of 100 patients is available at https://doi.org/10.5281/zenodo.24074191.
The code is available from the corresponding author upon reasonable request.

\bmhead{Competing interests}
The authors declare that they have no competing interests.

\bmhead{Funding}
The work was supported by the Russian Science Foundation grant No 25-71-10088.

\bmhead{Authors' contributions}
SI and MS conceived and designed the study and drafted the manuscript. AS and SM contributed to data preprocessing and analysis. AA and VG performed manual cell annotation. SI, AS, SM, AA, RH, and MS participated in manuscript writing and revision. AS, NA and SM conducted the deep learning experiments. AS prepared the figures. SI, SM, AS, and AA contributed to dataset. All authors read and approved the final manuscript.

\bmhead{Acknowledgements}
Not applicable.

\bibliography{sn-bibliography}

\end{document}